\documentclass[longauth]{aa}

\usepackage{graphicx}
\usepackage{txfonts}
\usepackage{subcaption}         
\usepackage{lscape}             
\usepackage{placeins}           

\begin{document}
\nolinenumbers
\let\linenumbers\relax

   \title{SN~2025bco: A luminous, slowly evolving Type~IIn supernova
   with long-lived hydrogen emission\thanks{Based in part on observations
   made with the Southern African Large Telescope (SALT).}}

         \author{
      Zi-Yang Wang\inst{1,2}
      \and Ning-Chen Sun\inst{1,2,3}\corrauth{sunnc@ucas.ac.cn}
      \and Qiang Xi\inst{1,2}
      \and David Aguado\inst{4,5}
      \and Ismael Pérez-Fournon\inst{4,5}
      \and Frédérick Poidevin\inst{4,5}
      \and Chun Chen\inst{6,7,8}
      \and Wenxiong Li\inst{2}
      \and César Rojas-Bravo\inst{1,2}
      \and Justyn Maund\inst{9}
      \and Klaas Wiersema\inst{10}
      \and Zhen Guo\inst{11,12}
      \and Javier Osses\inst{11,12}
      \and Samaporn Tinyanont\inst{13}
      \and Kanthanakorn Noysena\inst{13}
      \and Krittapas Chanchaiworawit\inst{13}
      \and Yiming Mao\inst{2,1}
      \and Junjie Jin\inst{2}
      \and Beichuan Wang\inst{2,1}
      \and Yu Zhang\inst{2}
      \and Min He\inst{2}
      \and Jie Zheng\inst{2}
      \and David Buckley\inst{14}
      \and Ze-Hui Peng\inst{19}
      \and Jie-Wei Zhao\inst{15,16}
      \and Ping Chen\inst{17,18}
      \and David López Fernández-Nespral\inst{4,5}
      \and Alicia López-Oramas\inst{4,5}
      \and Zexi Niu\inst{1,2}
      \and Yanan Wang\inst{2}
      \and Hong Wu\inst{2,1}
      \and Jifeng Liu\inst{2,1,3}
   }

   \institute{
      School of Astronomy and Space Science, University of Chinese Academy of Sciences, Beijing 100049, China
      \and National Astronomical Observatories, Chinese Academy of Sciences, Beijing 100101, China
      \and Institute for Frontiers in Astronomy and Astrophysics, Beijing Normal University, Beijing 102206, China
      \and Instituto de Astrofísica de Canarias, Vía Láctea, 38205 La Laguna, Tenerife, Spain
      \and Universidad de La Laguna, Departamento de Astrofísica, 38206 La Laguna, Tenerife, Spain
      \and School of Physics and Astronomy, Sun Yat-sen University, Zhuhai 519082, China
      \and CSST Science Center for the Guangdong-Hong Kong-Macau Greater Bay Area, Sun Yat-sen University, Zhuhai 519082, China
      \and Dipartimento di Fisica, Università di Napoli “Federico II”, Compl. Univ. di Monte S. Angelo, Via Cinthia, I-80126, Napoli, Italy
      \and Department of Physics, Royal Holloway, University of London, Egham TW20 0EX, United Kingdom
      \and Centre for Astrophysics Research, University of Hertfordshire, Hatfield AL10 9AB, UK
      \and Instituto de Física y Astronomía, Universidad de Valparaíso, ave. Gran Bretaña, 1111, Casilla 5030, Valparaíso, Chile
      \and Chinese Academy of Sciences South America Center for Astronomy (CASSACA), National Astronomical Observatories, CAS, Beijing 100101, China
      \and National Astronomical Research Institute of Thailand (Public Organization), 260 Moo 4, Donkaew, Maerim, Chiang Mai 50180, Thailand
      \and South African Astronomical Observatory, PO Box 9, Observatory 7935, Cape Town, South Africa
      \and South-Western Institute for Astronomy Research, Yunnan University, Kunming 650500, People's Republic of China
      \and Yunnan Key Laboratory of Survey Science, Yunnan University, Kunming, Yunnan 650500, People's Republic of China
      \and Institute for Advanced Study in Physics, Zhejiang University, Hangzhou 310058, China
      \and Institute for Astronomy, School of Physics, Zhejiang University, Hangzhou 310058, China
      \and School of Physics and Astronomy, Beijing Normal University, Beijing 100875, P.R. China
   }

   \date{}

  \abstract
   {Type~IIn supernovae (SNe~IIn) derive a substantial fraction of their
   luminosity from the interaction of the ejecta with dense, hydrogen-rich
   circumstellar material (CSM), thereby probing enhanced pre-supernova mass
   loss.}
   {We characterise SN~2025bco and investigate the properties of its CSM.}
   {We analyse multiband photometry extending to approximately 500~d and 33
   optical spectra spanning $+3.8$ to $+426.5$~d. We construct a common-band
   $gri$ pseudo-bolometric light curve and fit the multiband photometry from
   $-19.9$ to $+200.7$~d with the \textsc{MOSFiT} CSM-interaction model. We
   measure the evolution of H$\alpha$ and compare the spectra with other
   SNe~IIn and a published \textsc{CMFGEN} interaction sequence.}
   {We infer an explosion epoch of
   ${\rm MJD}=60713.3\pm0.3$ and a $44.5\pm1.4$~d rise to
   $M_{r,\rm max}=-20.17\pm0.18$~mag. The common-band luminosity reaches
   $\log_{10}(L_{gri}/{\rm erg\,s^{-1}})=43.16$. During the first month, the
   UV--optical continuum cools from approximately $(2.3$--$2.6)\times10^4$ to
   $1.3\times10^4$~K while the blackbody radius expands from
   $4.8\times10^{14}$ to $1.8\times10^{15}$~cm. H$\alpha$ persists to at
   least $+342.9$~d; its resolution-corrected effective total-profile FWHM
   is $1100$--$1600~{\rm km\,s^{-1}}$ at early phases and reaches
   $3700$--$4600~{\rm km\,s^{-1}}$ at later epochs, when its
   pseudo-equivalent width is larger. The \textsc{MOSFiT} fit gives conditional
   scales of $M_{\rm ej}\simeq7.2~M_\odot$, $M_{\rm CSM}\simeq2.6~M_\odot$,
   and $v_{\rm ej}\simeq7800~{\rm km\,s^{-1}}$, and favours a low-$s$,
   nearly constant-density limit over a steady $r^{-2}$ wind. The
   \textsc{CMFGEN} sequence broadly resembles the earlier Balmer morphology
   but underpredicts the stronger and broader H$\alpha$ emission at later
   comparison epochs.}
   {SN~2025bco is a luminous, slowly evolving SN~IIn with long-lived
   hydrogen emission consistent with an interaction-powered origin.
   The light-curve model favours a compact, low-$s$ CSM component with a
   model-dependent mass scale. Its connection to the late-time line emission
   remains uncertain, and neither a unique geometry nor a progenitor channel
   is established.}


   \maketitle

\section{Introduction}
Type~IIn supernovae (SNe~IIn) are observationally distinguished by
relatively narrow hydrogen emission lines superposed on broader components
\citep{Schlegel1990MNRAS.244..269S,Filippenko1997ARA&A..35..309F,
Kiewe2012ApJ...744...10K,Taddia2013A&A...555A..10T,
Ransome2021MNRAS.506.4715R,Fraser2020RSOS....700467F}. In
contrast to classifications that primarily trace the freely expanding SN
ejecta, the Type~IIn designation is largely a diagnosis of the immediate
circumstellar environment. When fast ejecta encounter dense, hydrogen-rich
circumstellar material (CSM), a coupled forward- and reverse-shock structure
converts kinetic energy into radiation and photoionises the unshocked gas. The narrow
line core is produced in this slowly moving CSM, whereas broader emission and
electron-scattering wings can arise in the shocked or optically thick
interaction region \citep{Smith2017hsn..book..403S,Dessart2015MNRAS.449.4304D,
Chevalier1994ApJ...420..268C,Chugai1997Ap&SS.252..225C,
Chugai2001MNRAS.326.1448C,Huang2018MNRAS.475.1261H}. Consequently, CSM interaction can both dominate
the luminosity and conceal the spectral signatures of the underlying
explosion.

SNe~IIn exhibit substantial diversity in peak luminosity, rise and decline
times, radiated energy, and spectroscopic evolution
\citep{Kiewe2012ApJ...744...10K,Taddia2013A&A...555A..10T,
Nyholm2020A&A...637A..73N,Ransome2021MNRAS.506.4715R,
Ransome2025ApJ...987...13R}. In a uniform analysis of 490 SNe~IIn,
\citet{Hiramatsu2026ApJ..1005...82H} identified faint--fast and
luminous--slow groups in luminosity--timescale space and a bimodal
radiated-energy distribution. They nevertheless found no clear transition
at the commonly adopted absolute-magnitude threshold of approximately
$-20$~mag for superluminous SNe~IIn. This
diversity is expected because the emergent radiation depends not only on the
ejecta energy and mass, but also on the CSM mass, radial extent, density
gradient, ionisation state, and geometry. The duration and efficiency of the
interaction can therefore encode the mass-loss history during the final
years to decades before core collapse, although different combinations of
ejecta and CSM properties may produce similar light curves
\citep{Moriya2013MNRAS.435.1520M,Moriya2014MNRAS.439.2917M,
Khatami2024ApJ...972..140K}.

The dense CSM inferred around SNe~IIn generally requires enhanced or
eruptive pre-SN mass loss beyond that expected from a steady line-driven
wind \citep{Kiewe2012ApJ...744...10K,Smith2014ARA&A..52..487S,
Moriya2014MNRAS.439.2917M}. Eruptions from luminous blue variable (LBV)-like
stars provide one possible channel, but they do not uniquely identify the
progenitor; binary interaction or
other late-stage instabilities may produce comparable CSM configurations
\citep{Gal-Yam2007ApJ...656..372G,Smith2011MNRAS.415..773S,
Chevalier2012ApJ...752L...2C,Quataert2012MNRAS.423L..92Q,
Fuller2017MNRAS.470.1642F,Woosley2017ApJ...836..244W,
Smith2017hsn..book..403S}. Observations of pre-explosion outbursts,
multi-peaked light curves, and long-lived multiwavelength emission are
consistent with CSM produced by multiple episodes of mass loss
\citep{Cai2026ApJ..1004L..37C}.
The persistent emission observed in long-lived SNe~IIn indicates that
dense CSM can extend over large radial scales
\citep{Stritzinger2012ApJ...756..173S,Fransson2014ApJ...797..118F,
Tartaglia2020A&A...635A..39T,Cai2026arXiv260630390C,
Rameshan2026arXiv260625896R}.
Spectropolarimetric observations of individual SNe~IIn indicate
departures from spherical symmetry
\citep{Kumar2019MNRAS.488.3089K,Smith2020MNRAS.499.3544S,
Bilinski2024MNRAS.529.1104B}.

Direct detections of SN~IIn progenitors in pre-explosion images remain
rare, with only a handful of events reported to date
\citep[e.g.][]{Gal-Yam2007ApJ...656..372G,Gal-Yam2009Natur.458..865G,
Smith2010AJ....139.1451S,Elias-Rosa2016MNRAS.463.3894E,
Niu2024ApJ...966L..20N}. SNe~IIn have
traditionally been linked to very massive LBV-like stars, motivated by
the high luminosities, blue colours, and pre-explosion variability of
several detected progenitors
\citep{Gal-Yam2007ApJ...656..372G,Smith2010AJ....139.1451S}.
However, a high pre-explosion luminosity does not necessarily imply a
correspondingly high initial mass
\citep{Smith2011MNRAS.415..773S}. For SN~2010jl,
\citet{Niu2024ApJ...966L..20N} found that the progenitor was more luminous
than expected from the surrounding stellar populations and suggested
that it was observed in outburst. Other directly detected progenitors
were also found to be brighter and/or bluer than expected from the
youngest stellar populations in their environments, suggesting
pre-explosion outbursts or a history of binary interaction
\citep{Niu2026ApJ..1001...44N}.

Local stellar populations offer an additional means of investigating
SN~IIn progenitors. H$\alpha$ imaging studies find both SNe~IIn
associated with star-forming regions and events without detectable
local H$\alpha$ emission
\citep{Habergham2014MNRAS.441.2230H,Ransome2022MNRAS.513.3564R}.
Integral-field spectroscopy also suggests that SNe~IIn with higher peak
luminosities favour lower-metallicity and/or younger environments, although these
two properties are correlated \citep{Moriya2023A&A...677A..20M}.
From HST imaging of 31 nearby SNe~IIn, \citet{Niu2026ApJ..1001...44N}
identified environments within star-forming regions, outside but near
such regions, and with no obvious signs of star formation. In their
sample, the brighter events preferentially occur in star-forming
regions, the faint events lie outside them, and events of intermediate
luminosity span all three environmental classes. Together, these studies
suggest a diversity of progenitor masses and evolutionary channels,
although environmental associations do not uniquely constrain the
properties of individual progenitors
\citep{Ransome2022MNRAS.513.3564R,Niu2026ApJ..1001...44N}.

Photometric and spectroscopic observations provide complementary
constraints on CSM interaction and the preceding mass loss. Multiband
light curves trace the luminosity, colour, and spectral energy
distribution (SED), while Balmer-line luminosities and profiles probe
the physical conditions in the emitting gas
\citep{Chugai2001MNRAS.326.1448C,
Huang2018MNRAS.475.1261H,Fransson2014ApJ...797..118F}.
Semi-analytical light-curve models, including the ejecta--CSM interaction
implementation in \textsc{MOSFiT}, provide model-dependent constraints
on ejecta and CSM properties
\citep{Moriya2013MNRAS.435.1520M,Khatami2024ApJ...972..140K,
Guillochon2018ApJS..236....6G,Villar2017ApJ...849...70V}.
Non-local thermodynamic equilibrium (non-LTE) radiative-transfer
calculations with codes such as \textsc{CMFGEN} provide complementary
predictions for the continuum and line evolution
\citep{Hillier1998ApJ...496..407H,
Dessart2015MNRAS.449.4304D,Dessart2023A&A...677A.105D}.

In this paper, we present a densely sampled optical study of SN~2025bco, a
luminous and slowly evolving hydrogen-rich interacting SN. Our data set
combines multiband photometry extending from the pre-discovery limits to
approximately 500~d after explosion with 33 optical spectra spanning
$+3.8$ to $+426.5$~d. Our aim is to place SN~2025bco within the observed
Type~IIn population,
assess whether its CSM is consistent with a steady-wind density profile,
and constrain the progenitor's pre-SN mass-loss history. We compare its
light curves, colours, common-band pseudo-bolometric luminosity, and
spectral evolution with those of other SNe~IIn. We further fit the
multiband light curve with a phase-limited \textsc{MOSFiT} CSM-interaction
model and compare the spectra qualitatively with a published
\textsc{CMFGEN} interaction sequence.

The paper is organised as follows. Section~2 presents the discovery,
host-galaxy, distance, and extinction information. Sections~3 and 4 describe
the photometric and spectroscopic evolution, respectively. Section~5
discusses the CSM properties and the implications for pre-SN mass loss,
and Sect.~6 summarises our conclusions.
Details of the observations and data reduction are given in
Appendix~\ref{app:observations_data_reduction}.

\section{Basic properties of SN~2025bco}
\label{sec:basic_sample_information}

\begin{figure}[!t]
    \centering
    \includegraphics[width=0.87\linewidth]{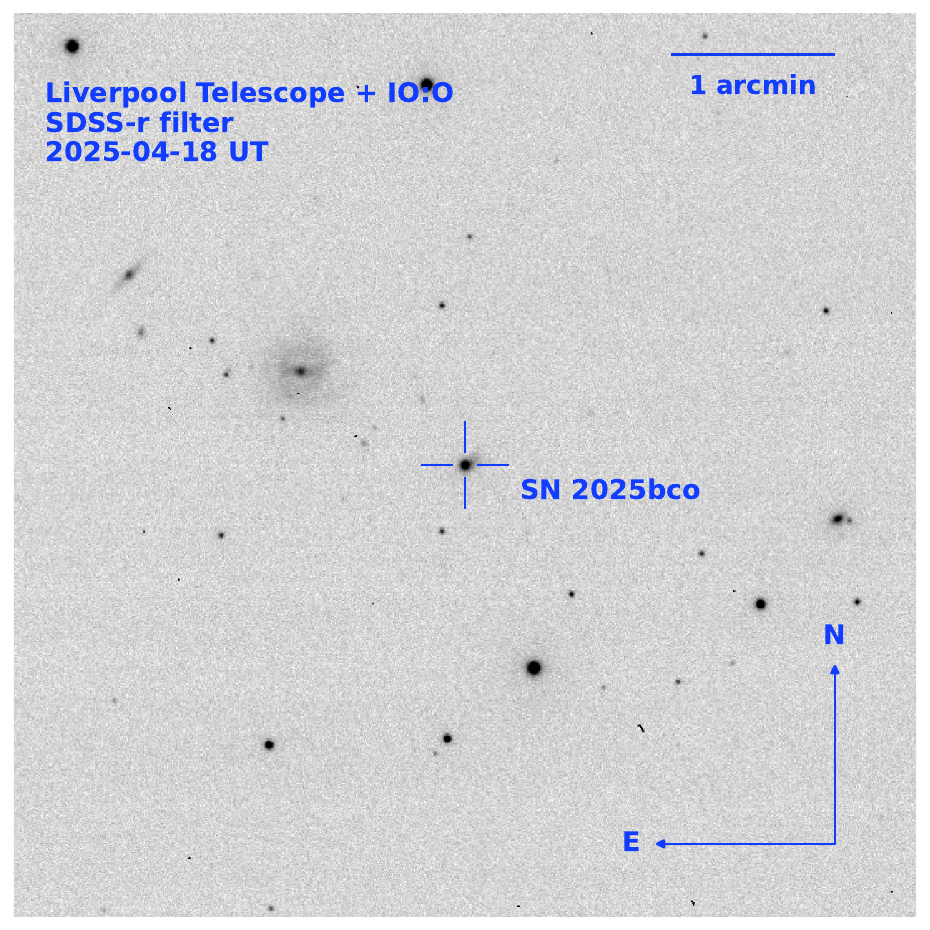}
    \caption{LT/IO:O SDSS $r$-band image, 2025 April 18 UT. Blue crosshairs mark SN~2025bco. Field: $5.5\arcmin \times 5.5\arcmin$; north up, east left.}
    \label{fig:sn2025bco_image}
\end{figure}

SN~2025bco (also known as ATLAS25bnf, ZTF25aafibim, GOTO25agb,
and WFST0509bawa) was discovered by the Asteroid Terrestrial-impact
Last Alert System (ATLAS) on 2025 February 9.2 UT
(MJD = 60715.2; UT dates are used throughout this article), at an
ATLAS $o$-band magnitude of 18.46 mag
\citep{Tonry2025TNSTR546....1T}. An earlier detection was obtained by
the Zwicky Transient Facility on 2025 February 8.5 UT
(MJD = 60714.5), when the transient had an $r$-band magnitude of
18.66 mag. Soon after discovery, SN~2025bco was initially classified as a young
Type~II SN from an ESO New Technology Telescope/EFOSC2 spectrum
\citep{Gillanders2025TNSCR569....1G}.
Unless stated otherwise, phases are quoted in the observer frame relative
to the adopted explosion epoch, $t_{\rm exp}={\rm MJD}\ 60713.3$
(2025 February 7.3 UT), inferred from the early light curve (Sect.~3.1).

SN~2025bco is located at
RA~=~$13^{\rm h}15^{\rm m}43\fs305$,
Dec~=~$-00\degr28\arcmin18\farcs54$ (J2000; see
Fig.~\ref{fig:sn2025bco_image}). It is associated with the galaxy
WISEA~J131543.18$-$002818.0, also catalogued as LEDA~1142503, whose
centre lies approximately 1\farcs9 from the SN position. The host has
a heliocentric redshift of $z_{\rm hel}=0.036330\pm0.000008$, or a
heliocentric recessional velocity of
$v_{\rm hel}=10891\pm2$~km~s$^{-1}$, measured from its SDSS spectrum
\citep{Albareti2017ApJS..233...25A}. We use $z_{\rm hel}$ to transform
spectroscopic wavelengths to the host-galaxy rest frame. For the distance
estimate only, we adopt the velocity corrected for Virgo infall, the Great
Attractor, and the Shapley Supercluster following
\citet{Mould2000ApJ...529..786M},
$v_{\rm flow}=11530\pm40$~km~s$^{-1}$. As no redshift-independent
distance is available for the host, adopting
$H_0=73\pm5$~km~s$^{-1}$~Mpc$^{-1}$
\citep{Stritzinger2014AandA...561A.146S} gives a Hubble-flow distance of
$d_H=158\pm11$~Mpc and a distance modulus of
$\mu_H=35.99\pm0.15$~mag, with the uncertainty in $H_0$ propagated into
these estimates.
The Milky Way foreground reddening
in the direction of SN~2025bco is $E(B-V)_{\rm MW}=0.019$~mag
\citep{Schlafly2011ApJ...737..103S}.

No significant narrow Na~I~D absorption is detected at the redshift
of the host galaxy in any of the NOT/ALFOSC spectra. Given the
approximately 16.2~\AA\ spectral resolution, at which the Na~I~D
doublet is unresolved, we estimate a conservative $3\sigma$ upper
limit of $\mathrm{EW}(\mathrm{Na\,I\,D})_{\rm host}<0.6$~\AA. Using
the empirical relation of \citet{Poznanski2012MNRAS.426.1465P}, this
corresponds nominally to $E(B-V)_{\rm host}\lesssim0.07$~mag, or
$A_{V,\rm host}\lesssim0.22$~mag for $R_V=3.1$. Because the
Na~I~D--reddening relation has substantial intrinsic scatter,
particularly for low-resolution spectra
\citep{Poznanski2011MNRAS.415L..81P}, we do not regard this value as
a measurement. We therefore treat the host-galaxy extinction as
negligible in our analysis and retain $E(B-V)_{\rm host}\lesssim0.07$~mag
as a conservative upper limit.
No $K$ corrections are applied to the reported photometry. For
$z=0.036330$, the empirical SN~IIn relation of
\citet{Nyholm2020A&A...637A..73N} yields a peak $r$-band correction of
approximately $0.05$~mag, smaller than the $0.15$~mag uncertainty in
the distance modulus.

\section{Photometry}
\label{sec:Photometry}
\subsection{Light curves}

\begin{figure*}[!t]
    \centering
    \includegraphics[width=1\linewidth]{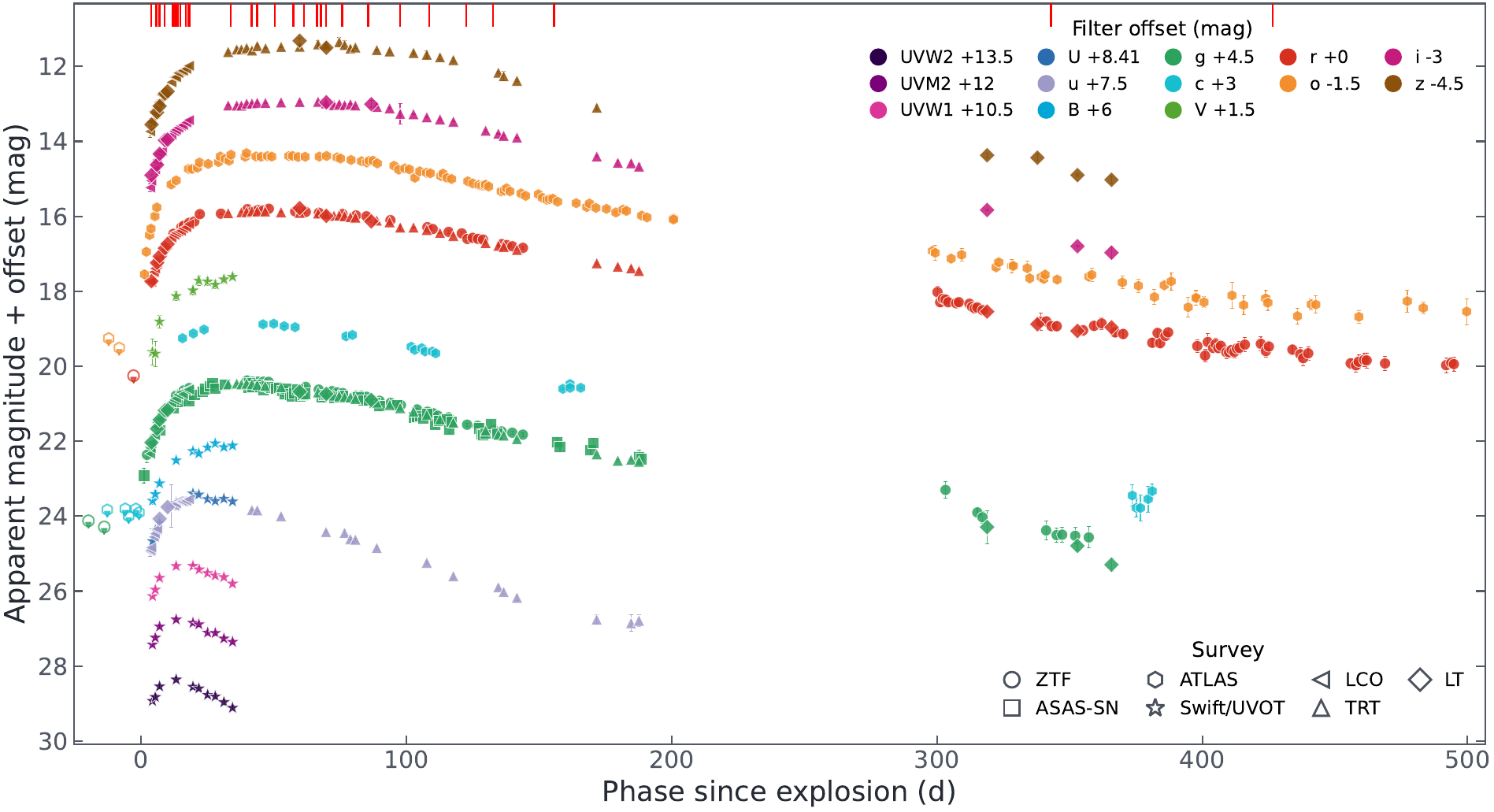}
    \caption{Multiband light curves of SN~2025bco in observer-frame days since explosion
    ($t_{\rm exp}={\rm MJD}\ 60713.3$). Apparent magnitudes are uncorrected for extinction
    (ground-based: AB; Swift/UVOT: Vega). Red ticks mark spectra. Colours identify filters,
    shapes identify surveys or instruments, and the legend lists offsets. Filled symbols
    are detections; open symbols with downward arrows are upper limits.}
    \label{fig:sn2025bco_multiband_lightcurve}
\end{figure*}

Figure~\ref{fig:sn2025bco_multiband_lightcurve} presents the ultraviolet
and optical light curves of SN~2025bco, which show a broad optical maximum
followed by a decline that is faster in the blue bands than in $r$.

We estimate the explosion epoch by fitting the early ATLAS $o$-band
fluxes with
\begin{equation}
    F(t)=B+A\left[\max\left(t-t_{\rm exp},0\right)\right]^n,
    \label{eq:sn2025bco_early_rise}
\end{equation}
where $B$ is a constant flux baseline accounting for possible image-subtraction
residuals, $A$ is a normalisation, and $n$ is a free power-law index.
Fitting the rise below half the observed maximum
\citep{Gonzalez-Gaitan2015MNRAS.451.2212G}, including pre-explosion
measurements, gives $t_{\rm exp}={\rm MJD}\ 60713.3\pm0.3$ and
$n=0.96^{+0.07}_{-0.06}$. This epoch lies between the last deep
non-detection at MJD~60712.5 and the first robust detection at
MJD~60714.5.

We determine the $r$-band maximum by fitting weighted second-order
polynomials to the photometry near maximum
\citep[e.g.][]{Hosseinzadeh2017ApJ...836..158H}.
Uncertainties are estimated by Monte Carlo resampling over several
fitting intervals, with a 0.10~mag uncertainty floor for the peak magnitude.
The $r$-band maximum occurs at
$t_{r,\rm max}={\rm MJD}\ 60757.8^{+1.1}_{-1.2}$, with a peak apparent
magnitude of $m_{r,\rm max}=15.86\pm0.10$~mag (AB).
Using the adopted distance modulus and correcting for Milky Way
extinction, we derive a peak absolute magnitude of
$M_{r,\rm max}=-20.17\pm0.18$~mag.
The rise time from the adopted explosion epoch to the $r$-band maximum
is $44.5\pm1.4$~d.

\begin{figure}
    \centering
    \includegraphics[width=\columnwidth]{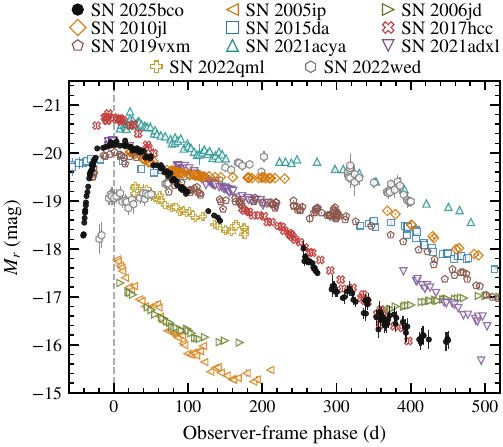}
    \caption{Observer-frame absolute $r$-band light curves of SN~2025bco
    (filled black circles) and the comparison sample (open coloured symbols).
    Comparison data are from
    \citet{Stritzinger2012ApJ...756..173S} for SNe~2005ip and 2006jd,
    \citet{Fransson2014ApJ...797..118F} for SN~2010jl,
    \citet{Tartaglia2020A&A...635A..39T} for SN~2015da,
    \citet{Moran2023A&A...669A..51M} for SN~2017hcc,
    \citet{Cai2026arXiv260630390C} for SN~2019vxm, and
    \citet{Salmaso2025A&A...695A..29S} for SNe~2021acya, 2021adxl,
    2022qml, and 2022wed.
    Phases are relative to maximum (discovery for SNe~2005ip and 2006jd;
    $R$-band maximum for SN~2019vxm \citep{Rameshan2026arXiv260625896R}).
    Comparison photometry is corrected for Galactic reddening (total for SN~2015da).
    Errors are statistical, excluding distance and extinction systematics. Two isolated
    SN~2017hcc outliers are excluded; SN~2022qml is included as a possible Type~Ia-CSM boundary object.}
    \label{fig:sn2025bco_absolute_r_comparison}
\end{figure}

To compare the $r$-band brightness and long-term decline of SN~2025bco, we select interacting SNe with published multiband photometry, focusing on events with prolonged interaction. The sample spans a range of luminosities and decline rates and includes objects showing rebrightening. Figure~\ref{fig:sn2025bco_absolute_r_comparison} compares the absolute
$r$-band light curve with those of the selected interacting SNe.
SN~2025bco lies among the luminous events in this comparison.
Its peak magnitude is close to that of SN~2019vxm ($M_r=-20.01$~mag).
Within their overlapping phase coverage during the first approximately
100~d after their respective adopted maxima, the two SNe have similar
$r$-band brightnesses, but SN~2019vxm declines more slowly thereafter.
SN~2025bco also has an $r$-band brightness comparable to that of
SN~2010jl at approximately 20--50~d after their respective adopted
maxima, but SN~2025bco subsequently declines more rapidly.
At approximately 250--400~d after their respective adopted maxima,
SN~2025bco and SN~2017hcc have similar $r$-band brightnesses and
overall decline trends, although SN~2017hcc was brighter near maximum.

\subsection{(Pseudo-)bolometric luminosity and continuum evolution}
\label{sec:phot:bolometric}

\begin{figure}[!t]
    \centering
    \includegraphics[width=\columnwidth]{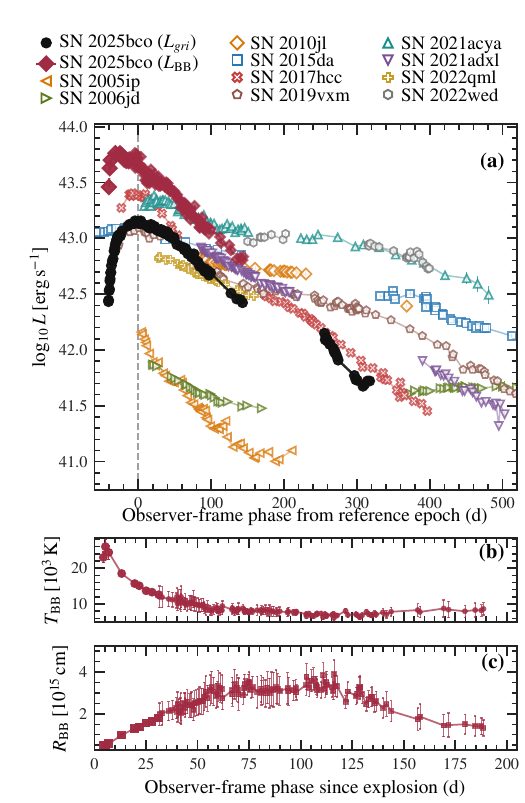}
    \caption{(Pseudo-)bolometric luminosity and continuum evolution.
    (a) Common-band $gri$ luminosities, with SN~2025bco in black circles and its continuum $L_{\rm BB}$ in dark-red diamonds.
    (b,c) $T_{\rm BB}$ and $R_{\rm BB}$. Large symbols denote UV--optical fits; small symbols denote optical-only $giz$ fits after 31.2~d through 200~d since explosion.
    Observer-frame phases are relative to maximum or discovery in (a), and to explosion in (b,c).
    Pointwise errors exclude distance, reddening, interpolation, and model systematics.
    We omit three $gri$ integrations with discrepant $g$ inputs and, from all three blackbody quantities,
    ten optical-only fits flagged by cross-survey, local-trend, and visual checks. Comparison photometry:
    \citet{Stritzinger2012ApJ...756..173S},
    \citet{Fransson2014ApJ...797..118F},
    \citet{Tartaglia2020A&A...635A..39T},
    \citet{Moran2023A&A...669A..51M}, and
    \citet{Salmaso2025A&A...695A..29S}; the SN~2019vxm photometric
    compilation is from \citet{Cai2026arXiv260630390C}, while its adopted
    reference maximum follows \citet{Rameshan2026arXiv260625896R}.}
    \label{fig:sn2025bco_bolometric_comparison}
\end{figure}

To compare SN~2025bco with the comparison sample using a common set of
photometric bands, we construct the $gri$ pseudo-bolometric light curves,
$L_{gri}$, shown in Fig.~\ref{fig:sn2025bco_bolometric_comparison} using
\textsc{SuperBol}
\citep{Lusk2017PASP..129d4202L,Nicholl2018RNAAS...2..230N}.
Within their common temporal coverage,
the $g$ and $i$ light curves are linearly interpolated to the $r$-band
epochs. The resulting flux-density SED is integrated by the trapezoidal
rule, with zero flux at the outer filter edges.

For SN~2025bco, we also fit a blackbody to the early
$UVW2,UVM2,UVW1,u,U,B,g,V,i,z$ photometry. We exclude $r$ and ATLAS-$o$
because of H$\alpha$ contamination, and omit the broad, overlapping
ATLAS-$c$ band. Following \textsc{SuperBol}, the model flux below
3000~\AA\ is multiplied by $\lambda/(3000~\text{\AA})$ to account
approximately for UV suppression. After the UV coverage ends, we use
$giz$ fits only through 200~d after explosion; the later, sparsely sampled
optical SEDs provide insufficient constraints on the UV extrapolation.
The continuum luminosity estimate, $L_{\rm BB}$, combines the integral
over the selected observed bands with the fitted UV and near-IR
extrapolations. It is not a measurement of the total luminosity including
the full emission-line contribution.

The highest sampled $gri$ luminosity of SN~2025bco is
$\log_{10}(L_{gri}/{\rm erg\,s^{-1}})=43.16$, reached near its $r$-band maximum.
This is comparable to the highest sampled luminosities of SNe~2015da and
2019vxm, but below those of SNe~2017hcc and 2021acya. SN~2019vxm is a
close luminosity analogue over the first approximately 100~d relative to
their adopted optical maxima. By approximately $+300$~d, however,
$\log_{10}(L_{gri}/{\rm erg\,s^{-1}})$ is 41.73 for SN~2025bco and
42.39 for SN~2019vxm. SN~2025bco also declines more rapidly than
SNe~2010jl and 2021acya over their overlapping post-maximum coverage.
It therefore lies among the luminous events in the selected Type~IIn
sample, but does not maintain its optical luminosity as long as these
slowly declining objects.

The early UV--optical fits reach
$\log_{10}(L_{\rm BB}/{\rm erg\,s^{-1}})=43.76$. Over the first month,
$T_{\rm BB}$ decreases overall from approximately
$(2.3$--$2.6)\times10^4$ to $1.3\times10^4$~K, while $R_{\rm BB}$
increases from $4.8\times10^{14}$ to $1.8\times10^{15}$~cm.
The optical-only fits suggest further cooling to around
$7\times10^3$~K and a radius of a few $10^{15}$~cm, followed by a
decrease in the effective emitting radius. Restoring the omitted
pre-200-d fits leaves the highest continuum luminosity and these broad
trends unchanged, although the individual temperature and radius extrema
depend on the selection. The optical-only estimates remain
model-dependent because these bands do not bracket the SED peak.

\subsection{Colour evolution}

\begin{figure}[!t]
    \centering
    \includegraphics[width=\columnwidth]{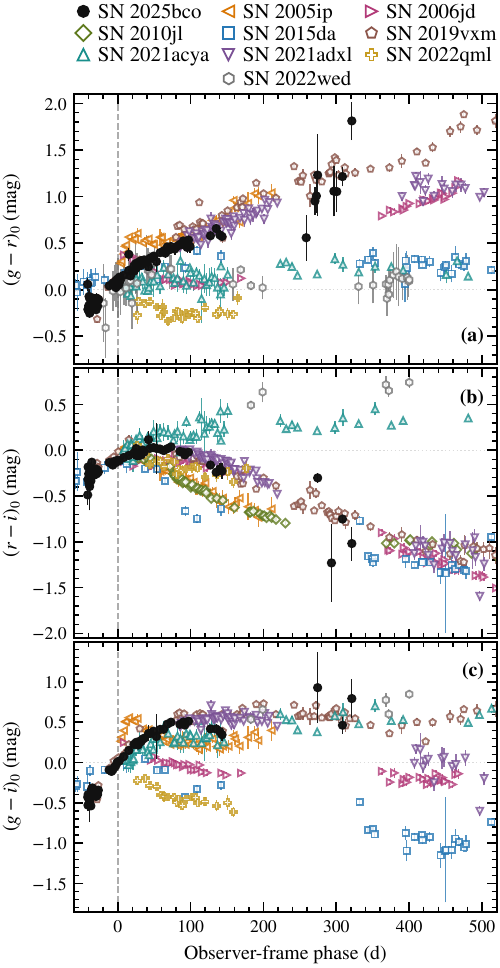}
    \caption{Dereddened $g-r$, $r-i$, and $g-i$ (top to bottom) for SN~2025bco (filled black circles) and comparison interacting SNe (open coloured symbols).
    Colours pair same-instrument measurements within 0.12~d; errors are $1\sigma$ statistical. SN~2010jl appears only in $r-i$.
    Observer-frame phases are relative to optical maximum ($r$ for SN~2025bco, $R$ for SN~2019vxm) or discovery (SNe~2005ip and 2006jd).
    We correct for Galactic reddening (total for SN~2015da), with no $S$- or $K$-corrections. Comparison photometry:
    \citet{Stritzinger2012ApJ...756..173S},
    \citet{Fransson2014ApJ...797..118F},
    \citet{Tartaglia2020A&A...635A..39T}, and
    \citet{Salmaso2025A&A...695A..29S}; the SN~2019vxm photometric
    compilation is from \citet{Cai2026arXiv260630390C}, while its adopted
    reference maximum follows \citet{Rameshan2026arXiv260625896R}.}
    \label{fig:sn2025bco_color_evolution}
\end{figure}

Figure~\ref{fig:sn2025bco_color_evolution} shows the $g-r$, $r-i$, and
$g-i$ colour evolution of SN~2025bco and the comparison SNe. Phases
for SN~2025bco in this subsection are observer-frame days relative to its
$r$-band maximum. Its $(g-r)_0$ colour evolves towards the red, from
approximately $-0.2$~mag at $-29.6$~d to $0.6$~mag at $+140.2$~d.
The $(r-i)_0$ colour initially approaches zero after maximum, before
turning towards the blue and reaching approximately $-0.2$~mag at
$+140.2$~d. Meanwhile, $(g-i)_0$ increases from approximately
$-0.4$~mag at $-29.6$~d to $0.5$~mag at $+90.1$~d, followed by a modest
decrease up to $+140.2$~d. The late-time measurements at
$+258.7$--$+321.3$~d in $g-r$ and $+274.4$--$+321.3$~d in $r-i$ show
redder $g-r$ and bluer $r-i$ than at early phases.

Optical colour-evolution rates vary among SNe~IIn
\citep{Nyholm2020A&A...637A..73N}. In our comparison, SNe~2021acya and
2022wed remain relatively blue in $g-r$ with little evolution after maximum,
whereas SNe~2019vxm and 2021adxl show an overall evolution towards redder
colours. SN~2025bco shows a similar overall redward evolution to
SNe~2019vxm and 2021adxl. At late phases, these two comparison SNe also
show blue $r-i$ colours similar to those of SN~2025bco.

For SN~2025bco, the redder $g-r$ and bluer $r-i$ at late times are
consistent with an increasing H$\alpha$ contribution relative to the
continuum in the $r$ passband
\citep[e.g.][]{Moran2023A&A...669A..51M,Salmaso2025A&A...695A..29S}.
Although $g-i$ excludes $r$, its late-time evolution remains poorly
constrained by the sparse measurements and their uncertainties. Emission lines in
$g$ and $i$ also limit its use as a continuum-temperature indicator.

\subsection{Light-curve modelling}
\label{sec:lc_model}

The strong H$\alpha$ emission throughout the observed spectral evolution
motivates an interaction-powered model. We fit the multiband light curve
with the \textsc{MOSFiT} \texttt{csm}
module \citep{Guillochon2018ApJS..236....6G,Villar2017ApJ...849...70V,
Jiang2020RNAAS...4...16J}, which converts forward- and reverse-shock power
from ejecta--CSM interaction into thermal radiation. The model assumes
spherical symmetry, a single CSM density law
$\rho_{\rm CSM}(r)=\rho_0(r/R_0)^{-s}$ between its initial inner and outer
boundaries, and a broken-power-law ejecta profile with
inner and outer indices $\delta$ and $n$. It uses a blackbody-like SED
with a fitted temperature floor. We fix $\delta=0$, the opacity to
$\kappa=0.34~{\rm cm^2\,g^{-1}}$, and the conversion efficiency to
$\epsilon=0.5$.

\begin{figure}[!t]
    \centering
    \includegraphics[width=\columnwidth]{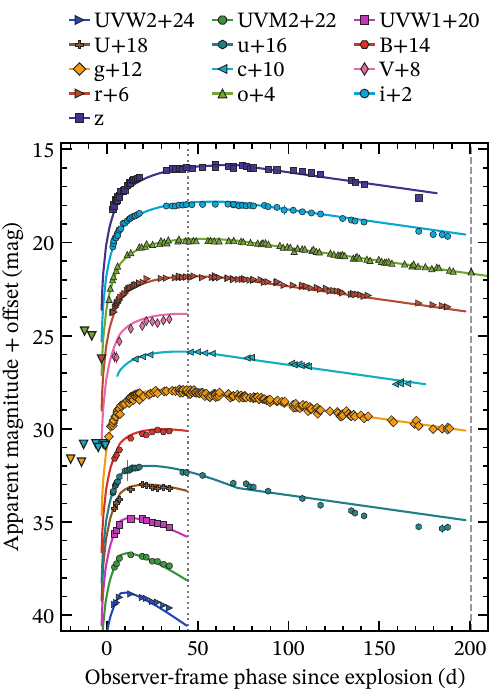}
    \caption{Fiducial \textsc{MOSFiT} CSM-interaction fit from $-25$ to $+210$ observer-frame days since explosion.
    The legend lists magnitude offsets. Filled symbols show fitted detections and photometric errors; downward triangles mark upper limits.
    Curves and shading give the posterior median and central 68\% posterior-predictive interval.
    Dotted and dashed lines mark $r$-band maximum and the $+200.7$~d fit boundary, respectively.
    Figure~\ref{fig:sn2025bco_multiband_lightcurve} includes the unfitted late data.}
    \label{fig:sn2025bco_mosfit_lc}
\end{figure}

The fiducial fit uses all available passbands over observer-frame phases
$-19.9$ to $+200.7$~d relative to the adopted explosion epoch, including
pre-discovery upper limits (Fig.~\ref{fig:sn2025bco_mosfit_lc}). We use
the observed magnitudes, instrument-specific response curves, and the
parameters adopted in Sect.~\ref{sec:basic_sample_information}.
We adopt the broad priors of
\citet{Ransome2025ApJ...987...13R}, with $s$ restricted to $0\leq s\leq2$,
and use dynamic nested sampling \citep{Speagle2020MNRAS.493.3132S}.
The later observations are excluded from the fit because the model SED
does not account for the H$\alpha$ contribution to the $r$ and ATLAS $o$
bands.

The all-band fit gives
$M_{\rm ej}=7.2^{+0.6}_{-0.5}~M_\odot$ and
$M_{\rm CSM}=2.62^{+0.07}_{-0.11}~M_\odot$. The kinetic energy derived
using $E_{\rm k}=(3/10)M_{\rm ej}v_{\rm ej}^2$ is
$E_{\rm k}=2.61^{+0.20}_{-0.15}\times10^{51}$~erg, where $v_{\rm ej}$ is
the characteristic ejecta velocity.
The fitted and derived parameters are listed in
Table~\ref{tab:mosfit_parameters}, and the posterior distributions of
the eight principal fitted parameters are shown in
Fig.~\ref{fig:sn2025bco_mosfit_corner}
(Appendix~\ref{app:mosfit_posteriors}).

\begin{table}[!t]
    \caption{Fiducial all-band \textsc{MOSFiT} \texttt{csm} parameters,
    conditional on the adopted semi-analytical interaction model.}
    \label{tab:mosfit_parameters}
    \centering
    \begin{tabular}{lc}
        \hline\hline
        Parameter & Posterior median and 68\% interval \\
        \hline
        $M_{\rm ej}$ ($M_\odot$) & $7.2^{+0.6}_{-0.5}$ \\
        $M_{\rm CSM}$ ($M_\odot$) & $2.62^{+0.07}_{-0.11}$ \\
        $v_{\rm ej}$ (km~s$^{-1}$) & $7790^{+100}_{-90}$ \\
        $R_0$ (AU) & $7^{+7}_{-4}$ \\
        $\rho_0$ ($10^{-12}$~g~cm$^{-3}$) & $5.2^{+0.9}_{-0.5}$ \\
        $s$ & $0.08^{+0.09}_{-0.05}$ \\
        $n$ & $11.74^{+0.18}_{-0.27}$ \\
        $T_{\min}$ (K) & $6590^{+50}_{-40}$ \\
        $E_{\rm k}$ ($10^{51}$~erg) & $2.61^{+0.20}_{-0.15}$ \\
        \hline
    \end{tabular}
    \tablefoot{Quoted uncertainties are weighted 16th--84th-percentile
    intervals. The kinetic energy is derived from the posterior samples
    rather than fitted independently. Here $R_0$ is the initial inner CSM
    radius and $\rho_0$ is the density at $R_0$. The mass $M_{\rm CSM}$
    refers to this modelled component, not to any additional outer material.}
\end{table}

Integrating the adopted density law for each joint posterior sample gives
an initial outer CSM radius of approximately 44~AU
($6.5\times10^{14}$~cm; central 68\% interval 42--45~AU).
The forward- and reverse-shock power terms terminate at approximately
$+7$ and $+11$~d, respectively, on the observer-frame time axis used in
this paper. This conversion includes the fitted model epoch, which is
approximately 3.45~d earlier than the adopted explosion epoch.
The characteristic diffusion time is approximately 76~d in the rest
frame (79~d in the observer frame); it is not a cutoff time for the
emergent radiation. Thus, within this solution, the
later fitted light curve is powered predominantly by delayed release of
energy deposited at early times, rather than continued shock input.
These are conditional model diagnostics, not direct measurements of when
the shocks cease supplying energy in SN~2025bco.

The inferred density index lies near its lower prior boundary, while
the temperature floor approaches its upper boundary. To test the
preference for low $s$, we repeated the fit with $s$ fixed at 0 and 2.
The $s=0$ solution gives a fit comparable to the free-$s$ result,
whereas $s=2$ has a lower log-evidence ($\Delta\ln Z=-30.8$ relative to
$s=0$). Within this model,
the data favour a nearly constant CSM density over a single steady-wind
density law; this does not constrain departures from spherical symmetry
or exclude locally wind-like material. Excluding $r$ over the same time
window gives overlapping 68\% intervals for the ejecta mass, CSM mass,
and velocity compared with the all-band fit. The retained ATLAS $o$ band
also contains H$\alpha$, so this is not a line-free continuum fit.
The inferred initial inner CSM radius $R_0$ varies from approximately 2 to 21~AU
across the free-$s$, fixed-$s=0$, and
no-$r$ fits; this range is not a statistical confidence interval.
We retain the all-band, free-$s$ fit as the fiducial result, with its
parameters and uncertainties conditional on the adopted density profiles
and fixed model assumptions.

The inferred ejecta mass, CSM mass, and velocity lie within the central
68\% population intervals of the uniform \textsc{MOSFiT} analysis by
\citet{Ransome2025ApJ...987...13R}. Modelling the first 200~d of
SN~2019vxm with a similar method yielded comparable CSM mass and velocity,
but a larger ejecta mass
\citep{Lane2026ApJ..1003...19L}. The CSM mass of SN~2025bco is also
comparable to the few-solar-mass estimates for SNe~2023zkd and 2021qqp
\citep{Gagliano2025ApJ...989..182G,Hiramatsu2024ApJ...964..181H}.
These estimates depend on
the modelling assumptions adopted in each study.

\section{Spectroscopy}
\label{sec:spec}
\subsection{Spectral evolution and comparison}
\label{sec:spec:evo}
\label{sec:spec:comparison}

\begin{figure*}
    \centering
    \includegraphics[width=0.9\linewidth]{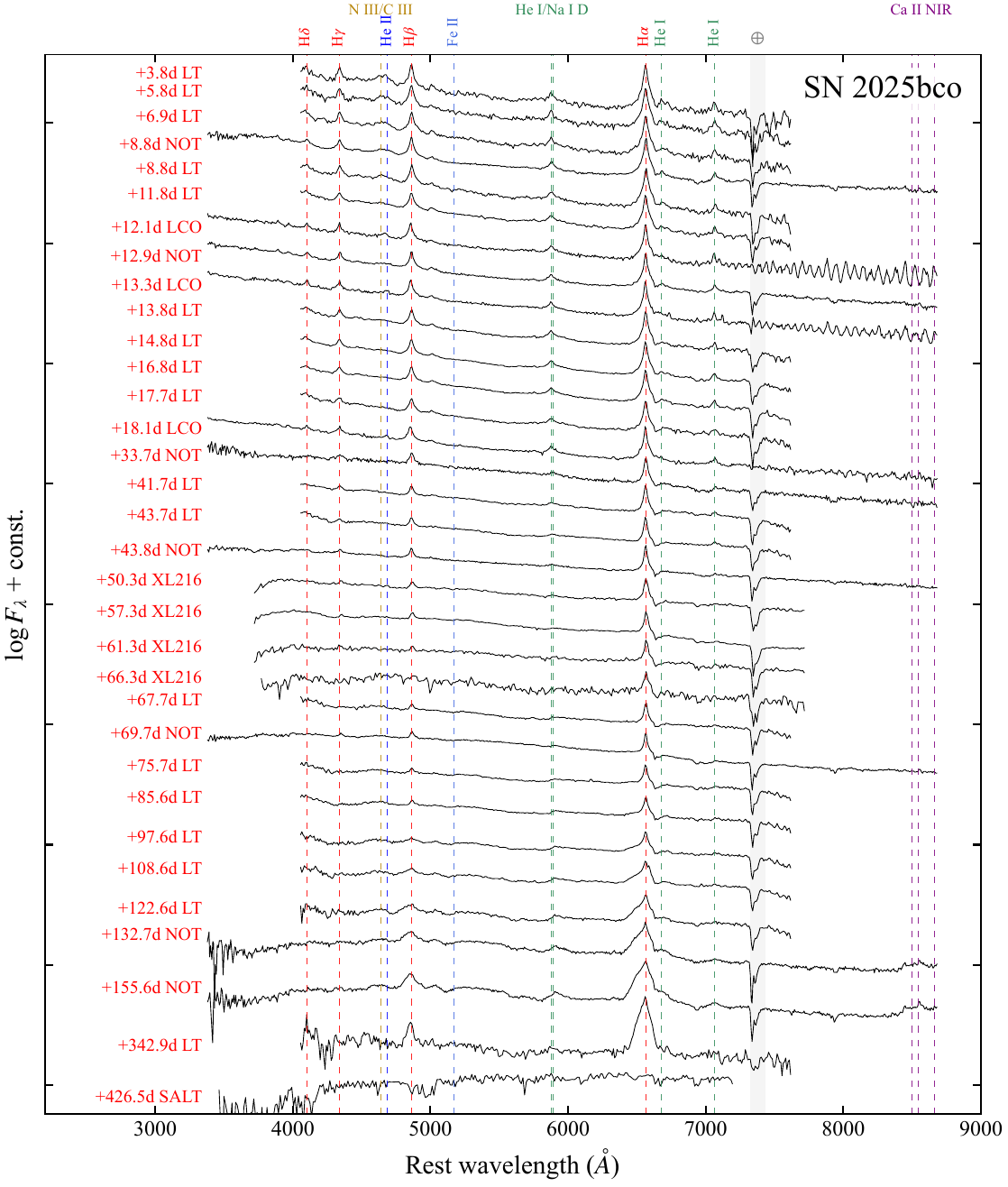}
    \caption{Spectral evolution of SN~2025bco. Wavelengths are shown in
    the host-galaxy rest frame using $z_{\rm hel}=0.036330$. The phase and
    telescope are given beside each spectrum; the phases are observer-frame
    days relative to $t_{\rm exp}={\rm MJD}\ 60713.3$. The spectra are displayed as
    $\log F_{\lambda}$ with arbitrary vertical offsets and have been
    median-binned for presentation. The LCO/FLOYDS spectra retain residual
    red-end fringing, which is not interpreted as weak spectral features.
    Dashed lines mark selected transitions;
    the grey band marked by $\oplus$ denotes the telluric A band.}
    \label{fig:sn2025bco_spectral_evolution}
\end{figure*}

\begin{figure*}[!t]
    \centering
    \includegraphics[width=\textwidth]{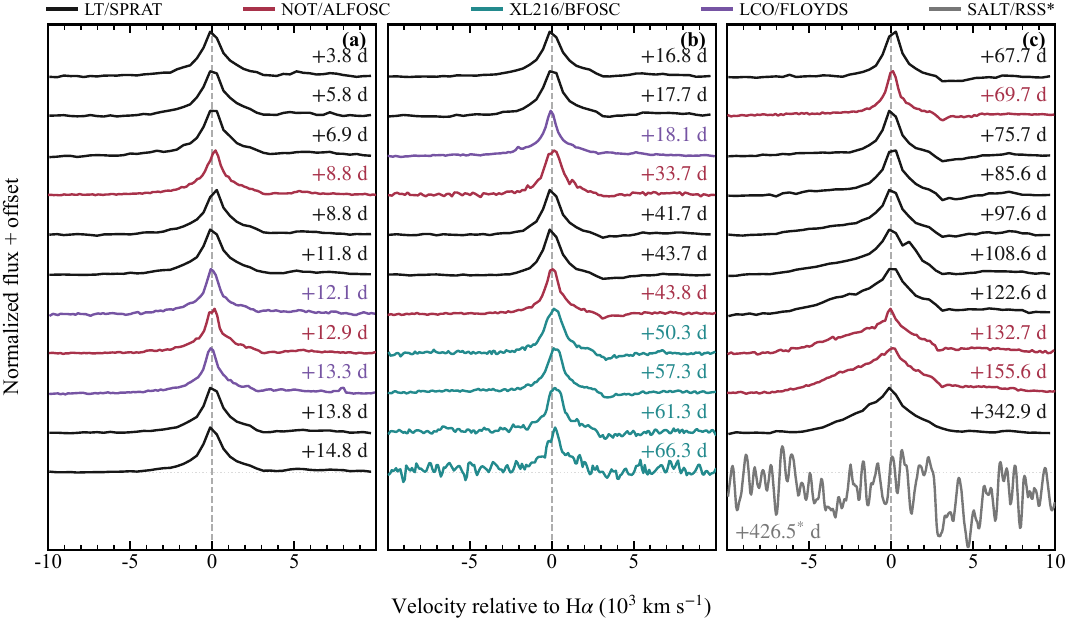}
    \caption{H$\alpha$ velocity profiles of SN~2025bco. The 33 spectra run top to bottom, then left to right, in observer-frame days since explosion.
    Profiles are continuum-subtracted, peak-normalised, and vertically offset. Native sampling and resolution are retained without further smoothing;
    unresolved core widths therefore depend on the instrument (colour). The dashed line marks zero velocity.
    The grey solid SALT/RSS profile at $+426.5$~d (asterisk) is low-S/N and host-dominated; it is excluded from quantitative line measurements.}
    \label{fig:sn2025bco_halpha_profiles}
\end{figure*}

\begin{figure}[!tp]
    \centering
    \includegraphics[width=\linewidth]{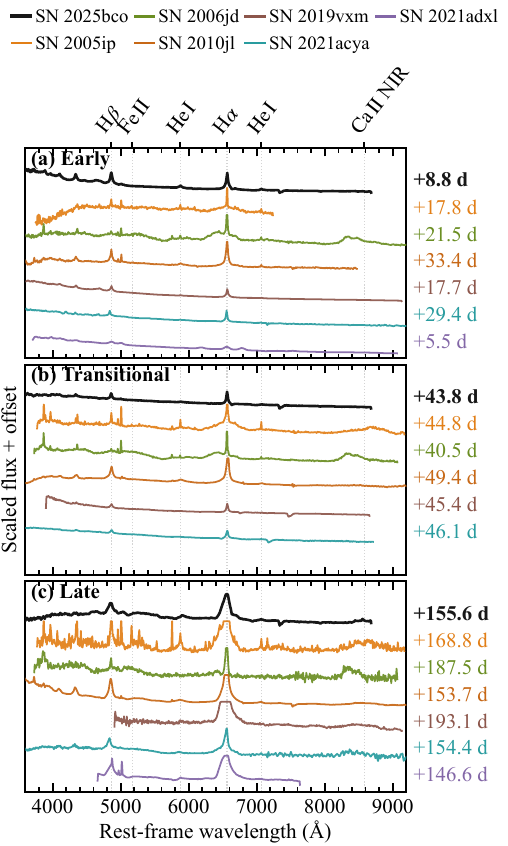}
    \caption{Rest-frame optical spectra at early, middle, and late stages,
    represented by SN~2025bco at $+8.8$, $+43.8$, and $+155.6$~d.
    References for the comparison spectra are
    \citet{Stritzinger2012ApJ...756..173S} for SNe~2005ip and 2006jd,
    \citet{Fransson2014ApJ...797..118F} for SN~2010jl,
    \citet{Cai2026arXiv260630390C,Rameshan2026arXiv260625896R}
    for SN~2019vxm,
    \citet{Salmaso2025A&A...695A..29S} for SN~2021acya, and
    \citet{Brennan2024A&A...690A.259B,Salmaso2025A&A...695A..29S}
    for SN~2021adxl.
    For display, each spectrum is scaled by a constant, smoothed with a $\sim$10~\AA\ kernel, and offset without continuum subtraction or wavelength extrapolation.
    Observer-frame phases are relative to discovery for SNe~2005ip, 2006jd, and 2021adxl, and to explosion otherwise.
    No SN~2021adxl spectrum matches the middle comparison window ($+40.5$--$+49.4$~d).
    Comparison spectra are corrected for reddening and redshift; SN~2019vxm uses already corrected products.
    Dotted lines mark H$\beta$, Fe~II~$\lambda5169$, He~I~$\lambda5876$, H$\alpha$, He~I~$\lambda7065$, and the Ca~II near-infrared triplet.}
    \label{fig:sn2025bco_full_spectral_comparison}
\end{figure}

Our sequence comprises 33 optical spectra spanning $+3.8$ to $+426.5$~d
after the adopted explosion epoch
(Fig.~\ref{fig:sn2025bco_spectral_evolution}); the observing log is given
in Table~\ref{tab:sn2025bco_spectroscopic_log}. The spectra are corrected
for Milky Way extinction and transformed from heliocentric air wavelengths
to the host-galaxy rest frame, with no nominal host-extinction correction.
All observed phases in this section are in the observer frame.
Figure~\ref{fig:sn2025bco_halpha_profiles} shows the H$\alpha$ profiles
at their native instrumental resolutions,
and Fig.~\ref{fig:sn2025bco_full_spectral_comparison} compares representative
spectra at $+8.8$, $+43.8$, and $+155.6$~d with SNe~2005ip, 2006jd,
2010jl, 2019vxm, 2021acya, and 2021adxl.
Differences in the adopted reference epochs limit precise phase matching,
so the spectra are compared by evolutionary stage. Differences in
instrumental resolution also affect the apparent narrow-line widths,
which are not interpreted as differences in CSM velocity.

Between $+3.8$ and $+18.1$~d, SN~2025bco has a steep blue continuum and
prominent Balmer emission from H$\alpha$ through H$\delta$. H$\alpha$
has a sharp central peak on a broader base with extended wings; the
narrow central component is unresolved at our spectral resolution.
H$\beta$ shows a similar, weaker profile. Weak features near
He~I~$\lambda5876$, $\lambda6678$, and $\lambda7065$ fade during the
first few weeks. A low-contrast 4600--4700~\AA\ blend, possibly associated
with N~III/C~III and He~II~$\lambda4686$, also weakens over this interval.
These identifications are tentative because of blending, including
He~I~$\lambda5876$ with Na~I~D. The blue continuum and Balmer-dominated
spectrum resemble those of
SNe~2010jl, 2019vxm, 2021acya, and 2021adxl in the early comparison panel.

Between $+33.7$ and $+69.7$~d, the continuum becomes flatter and redder.
The Balmer lines remain conspicuous, but H$\gamma$ and H$\delta$ weaken
relative to H$\alpha$, and the 4600--4700~\AA\ blend is no longer evident.
H$\alpha$ retains a sharp central peak and broad base, without the strong broad
P-Cygni absorption of a freely expanding Type~II photosphere. At
$+43.8$~d, the relatively smooth continuum and weak metal-line structure
are similar to SNe~2019vxm and 2021acya at $+45.4$ and $+46.1$~d.
At the available resolution and signal-to-noise ratio, we do not identify
the rich narrow-line spectrum seen in SN~2005ip. Emission around the
Ca~II near-infrared triplet is less prominent than in SN~2006jd in the
middle comparison panel. The H$\alpha$ line-to-continuum contrast is also weaker
than in SN~2010jl at $+49.4$~d.

From $+75.7$ to $+155.6$~d, the continuum fades and H$\alpha$ becomes
increasingly prominent. Its broad base is particularly conspicuous at
$+132.7$ and $+155.6$~d, while H$\beta$ remains detectable. A weak broad
excess near the Ca~II near-infrared triplet may be associated with blended
emission from these lines. At $+155.6$~d, the Balmer-dominated morphology resembles
SNe~2019vxm and 2021adxl in the late comparison panel. He~I and Fe~II
remain weak relative to H$\alpha$, unlike the rich emission-line spectrum
of SN~2005ip, and emission in the Ca~II triplet region is less prominent
than in SN~2006jd. At later epochs, strong H$\alpha$ emission persists
at $+342.9$~d, when an emission feature near H$\beta$ is also visible,
although its flux is less secure. By $+426.5$~d, SN~2025bco has become
very faint, and the SALT spectrum has low signal-to-noise ratio and
substantial host-galaxy contamination;
it is shown for completeness but excluded from the quantitative analysis.
The persistent narrow-centred Balmer emission with broad wings supports
a Type~IIn classification and long-lived interaction with hydrogen-rich
CSM \citep{Taddia2013A&A...555A..10T,Ransome2021MNRAS.506.4715R,
Salmaso2025A&A...695A..29S}.

\subsection{Optical continuum temperature}
\label{sec:spec:temperature}

We quantify the early continuum evolution using the 21 corrected spectra
between $+3.8$ and $+61.3$~d. We fit a single Planck function to the median
fluxes in selected continuum windows spanning 4160--7650~\AA, weighted by
their estimated uncertainties and chosen to avoid strong emission lines
\citep[e.g.][]{Fassia2001MNRAS.325..907F,Kankare2012MNRAS.424..855K,
Gangopadhyay2020MNRAS.499..129G,Moran2023A&A...669A..51M,
Brennan2024A&A...690A.259B}. The temperature uncertainties include the
formal fit error and systematic effects from the window selection and
relative flux calibration, with a systematic floor of 1000~K. We restrict
the interpretation to these early spectra because emission-line
contamination becomes more prominent at later epochs, with an additional
host-galaxy contribution in the latest spectra.

The optical continuum colour temperature is approximately
$(11.3$--$17.6)\times10^3$~K between $+3.8$ and $+18.1$~d and declines overall to
$(7.5$--$10.1)\times10^3$~K between $+41.7$ and $+61.3$~d. This cooling
is consistent with the progressive reddening of the optical continuum
described in Sect.~\ref{sec:spec:evo}.

The spectral temperatures are systematically lower than those obtained
from the contemporaneous UV--optical photometric SEDs. The spectral fits
constrain only the optical continuum slope, whereas the photometric fits
include UV data and adopt a UV-suppression prescription
(Sect.~\ref{sec:phot:bolometric}). Both the wavelength coverage and the
adopted SED prescription may contribute to this offset.
Here, $T_{\rm BB,spec}$ describes the optical continuum colour temperature,
not the gas or electron temperature. We retain the photometric SED
temperatures as the primary continuum estimates.

\subsection{Quantitative H$\alpha$ evolution}
\label{sec:spec:lines}

\begin{figure}[!tp]
    \centering
    \includegraphics[width=\columnwidth]{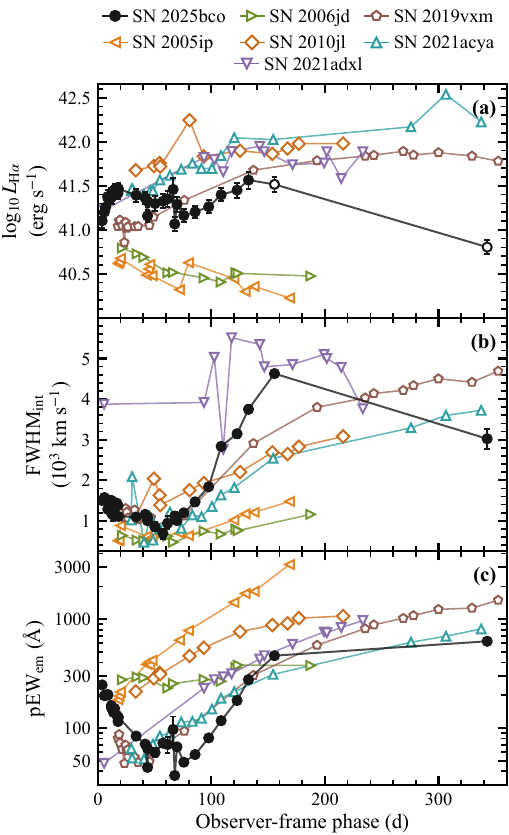}
    \caption{H$\alpha$ evolution of SN~2025bco and six Type~IIn SNe: integrated luminosity, resolution-corrected effective total-profile FWHM, and positive emission pEW.
    Filled black circles mark SN~2025bco; open black luminosity points use two-band calibrations ($+155.6$ and $+342.9$~d). Open coloured symbols mark comparison SNe.
    Observer-frame phases are measured from discovery for SNe~2005ip, 2006jd, and 2021adxl, and from explosion for SN~2025bco, SN~2010jl, SN~2019vxm, and SN~2021acya;
    they compare evolutionary stages, not sub-day timing.}
    \label{fig:sn2025bco_halpha_comparison}
\end{figure}

We measure the luminosity, effective total-profile FWHM, and emission
pseudo-equivalent width (pEW) of H$\alpha$, the strongest line throughout
the sequence \citep[e.g.][]{Chugai2001MNRAS.326.1448C,
Huang2018MNRAS.475.1261H,Moran2023A&A...669A..51M,
Salmaso2025A&A...695A..29S}. Figure~\ref{fig:sn2025bco_halpha_comparison}
shows these measurements together with the comparison SNe.
H$\beta$ weakens and its measured flux shows
cross-instrument scatter, so we do not use the Balmer decrement as an
extinction or density diagnostic. For comparison, we analyse 89 spectra
of the six SNe introduced in Section~\ref{sec:spec:evo}, using their
published reddening, distance, and instrumental-resolution information.
Only flux-calibrated spectra covering H$\alpha$ and both continuum
windows are retained, with duplicate epochs consolidated. The released
SN~2019vxm spectra are already dereddened and in the rest frame; their
per-epoch resolutions are taken from \citet{Cai2026arXiv260630390C}.

All spectra are measured with the same procedure. We fit a sigma-clipped
linear pseudo-continuum over 6200--6300 and 6860--6960~\AA\ and integrate
the residual flux within $\pm10\,000$~km~s$^{-1}$ of 6562.8~\AA.
The line luminosity uses the adopted distance, and the emission pEW is
\begin{equation}
  {\rm pEW}_{\rm em}=\int
  \frac{F_{\lambda}-F_{\lambda,\rm cont}}
       {F_{\lambda,\rm cont}}\,{\rm d}\lambda,
\end{equation}
with positive values for emission. The effective total-profile FWHM is
measured after smoothing with a 600~km~s$^{-1}$ kernel; instrumental and
smoothing widths are subtracted in quadrature. Instrumental widths are
assigned per epoch or setup from the local sky or arc lines and the
instrument configuration (Table~\ref{tab:sn2025bco_spectroscopic_log}).
The slit-filled sky-line widths provide only an approximate correction
for the point-source spectra. Uncertainties are estimated from 400
Monte Carlo realisations incorporating flux noise, continuum placement,
wavelength zero point, and the uncertainties in the LT and LCO instrumental widths.
Luminosity uncertainties additionally include photometric calibration
and distance errors; a 0.15-dex flux-scale uncertainty is adopted for
the comparison spectra.

The narrow H$\alpha$ component is not demonstrably resolved in the LT,
NOT, XL216, or LCO spectra. Their rest-frame instrumental FWHM corresponds
to approximately 650--1200~km~s$^{-1}$, providing only setup-dependent
upper limits on the narrow-component width. We therefore do not infer a
CSM velocity from it \citep{Cai2026arXiv260630390C,
Cai2026ApJ..1004L..37C,Rameshan2026arXiv260625896R}.
The corrected total-profile FWHM characterises the blended profile,
not the unresolved core or a direct shock or ejecta velocity.

Between $+3.8$ and $+18.1$~d, the effective FWHM is approximately
1100--1600~km~s$^{-1}$. The line luminosity increases overall from
$\log_{10}(L_{\rm H\alpha}/{\rm erg\,s^{-1}})=41.10$ to 41.47,
while the pEW declines overall from about 250 to 110--130~\AA\ as the continuum
brightens. Between approximately $+34$ and $+70$~d, the effective FWHM
reaches 700--1200~km~s$^{-1}$ and the pEW is 40--100~\AA.
Cross-instrument scatter exceeds the formal errors near $+44$ and
$+68$~d, indicating residual systematic uncertainty. Subsequently,
the effective FWHM increases to $3750^{+110}_{-100}$ and
$4630^{+80}_{-90}$~km~s$^{-1}$ at $+132.7$ and $+155.6$~d,
respectively. The corresponding pEWs are about 280 and 460~\AA, and
the logarithmic line luminosities are $41.56\pm0.10$ and
$41.52\pm0.09$. At $+342.9$~d, the effective FWHM is
$3020\pm240$~km~s$^{-1}$ and the pEW reaches about 630~\AA,
despite a decline in logarithmic luminosity to 40.80. The large late
pEW mainly reflects the fading continuum. The luminosities at
$+155.6$ and $+342.9$~d are less secure because only two photometric
bands anchor their absolute calibration.

In Fig.~\ref{fig:sn2025bco_halpha_comparison}, the H$\alpha$ luminosity
of SN~2025bco lies above SNe~2005ip and 2006jd but below SNe~2010jl,
2021acya, and 2021adxl over the sampled intervals. Its increasing
effective width and pEW resemble SN~2019vxm, whose FWHM grows from
approximately $1.1\times10^3$ to $3.8\times10^3$~km~s$^{-1}$ between
$+17.7$ and $+193.1$~d. In contrast to SN~2025bco, the H$\alpha$
luminosity of SN~2019vxm continues to rise over that interval and
remains high at $+352.6$~d. The late effective width of SN~2025bco
also resembles SN~2021adxl. These comparisons show persistent
interaction with differing line-luminosity evolution; the blended
widths alone do not determine the CSM density profile or shock velocity.

\subsection{Comparison with CMFGEN models}
\label{sec:spec:modeling}

\citet{Dessart2015MNRAS.449.4304D} investigated ejecta--CSM interaction
in luminous Type~IIn SNe using radiation-hydrodynamic simulations with
\textsc{HERACLES} and non-LTE spectral synthesis with \textsc{CMFGEN}
\citep{Hillier1998ApJ...496..407H}. Their calculations explore how the
ejecta kinetic energy and the mass and radial extent of the CSM affect
the light curves and spectra. Here, we compare the spectral evolution
of SN~2025bco with the published sequence of their reference model X.

Model X was originally constructed to approximately match the inferred
properties of SN~2010jl. It adopts an ejecta mass of $9.8~M_\odot$, a
kinetic energy of $10^{51}$~erg, and a CSM mass of approximately
$2.9~M_\odot$ extending from $10^{15}$ to $2\times10^{16}$~cm. The CSM
density follows an $r^{-2}$ law, with a lower normalisation beyond
$10^{16}$~cm \citep{Dessart2015MNRAS.449.4304D}. The public spectral
archive accompanying that study contains a time sequence for model X
only\footnote{\url{https://doi.org/10.5281/zenodo.5524979}}.
We retain its published input parameters and use it as a qualitative
reference for optically thick ejecta--CSM interaction, not as a fit to
the physical parameters of SN~2025bco.

\begin{figure}[!t]
    \centering
    \includegraphics[width=\linewidth]{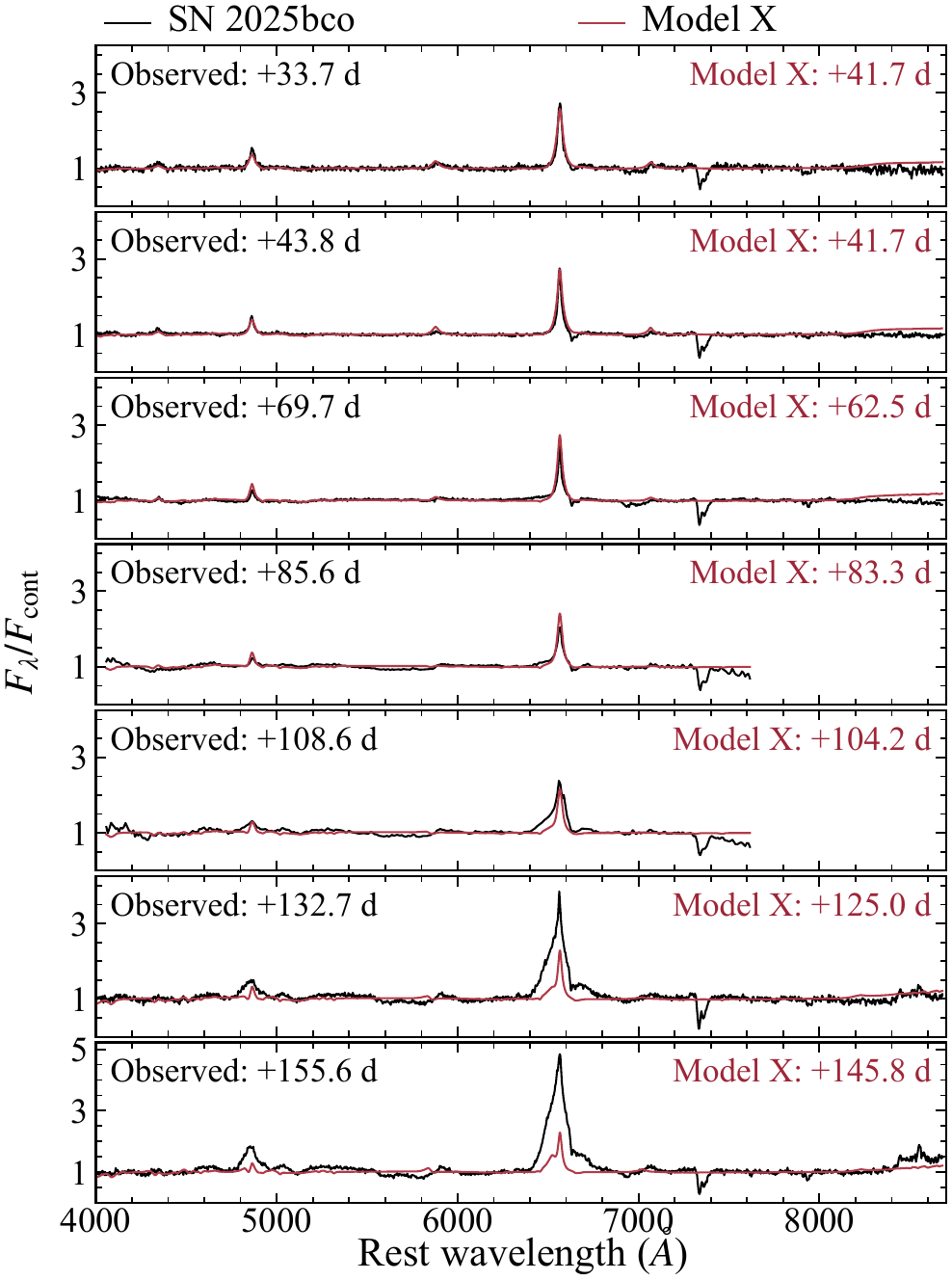}
    \caption{SN~2025bco (black) and the reference model-X sequence of \citet{Dessart2015MNRAS.449.4304D} (red) at comparable stages.
    Model spectra are convolved to the observed resolution. Both sequences are continuum-normalised without rescaling line amplitudes.
    Observed phases are observer-frame days since the adopted explosion epoch of SN~2025bco. Model-X phases are rest-frame days since the onset of interaction.}
    \label{fig:sn2025bco_cmfgen_modelx}
\end{figure}

Figure~\ref{fig:sn2025bco_cmfgen_modelx} presents the comparison for seven
observed spectra between $+33.7$ and $+155.6$~d. Each model spectrum is
convolved to the rest-frame instrumental resolution of the corresponding
observation, and both sequences are continuum-normalised. We therefore
compare relative line strengths and profiles rather than absolute
luminosities. The SN~2025bco phases are observer-frame times since
explosion, unlike the maximum-relative phases in
Fig.~\ref{fig:sn2025bco_absolute_r_comparison}. The model times are
rest-frame times since the onset of interaction, when the ejecta are
already 11.6~d old. The comparison thus follows the spectral evolution
rather than matching exact ages.

The model broadly resembles the observed Balmer emission and extended
wings from $+33.7$ to $+85.6$~d. By $+108.6$~d, the observed H$\alpha$
base is broader than the model prediction. The discrepancy increases
at $+132.7$ and $+155.6$~d, when H$\alpha$ is both stronger relative to
the continuum and broader than in the model; H$\beta$ is also
underpredicted. The earliest comparisons are less secure because the
spectral calculations neglect light-travel-time effects
\citep{Dessart2015MNRAS.449.4304D}. This partial agreement is consistent
with optically thick interaction, but model X does not account for the
later line evolution. Joint comparisons of light curves and spectra can
help distinguish between different CSM configurations
\citep{Dessart2023A&A...677A.105D}. The present comparison with a single
fixed-parameter sequence does not provide quantitative constraints on
the CSM mass or density structure of SN~2025bco.

\section{Discussion}
\label{sec:discussion}

\subsection{SN~2025bco in the Type~IIn population}

SN~2025bco combines a luminous, slowly rising optical light curve with
long-lived Balmer emission. It reached
$M_{r,\rm max}=-20.17\pm0.18$~mag after an observer-frame rise of
$44.5\pm1.4$~d, and its pseudo-bolometric luminosity peaked at
$\log_{10}(L_{gri}/{\rm erg\,s^{-1}})=43.16$. Strong H$\alpha$ emission
remains visible at $+342.9$~d, well after the continuum has faded. In the
uniform Type~IIn population studies of \citet{Nyholm2020A&A...637A..73N},
\citet{Ransome2025ApJ...987...13R}, and
\citet{Hiramatsu2026ApJ..1005...82H}, events
above the median luminosity generally evolve more slowly and form a
luminous--slow group. Although our observer-frame measurements and
common-band $L_{gri}$ are not identical to the rest-frame population
metrics used in those studies, the luminosity and rise time of SN~2025bco
place it naturally on the luminous--slow side of the Type~IIn distribution.
We do not attach a separate ``SLSN-IIn'' designation based only on its peak
magnitude, because the population shows no clear physical boundary at such
an absolute-magnitude threshold.

SN~2019vxm provides a particularly close recent comparison in both its
photometric and spectroscopic behaviour. It reached
$M_{V,\rm max}=-20.01\pm0.13$~mag after a rise of approximately 35~d and
subsequently evolved slowly, while its Balmer profiles became broader and
increasingly asymmetric after approximately 100~d
\citep{Tsvetkov2024AN....345e0166T,Lane2026ApJ..1003...19L,
Lelkes2026arXiv260523637L,Cai2026arXiv260630390C,
Rameshan2026arXiv260625896R}. These properties
resemble the luminous, slowly evolving light curve and progressive
strengthening and broadening of H$\alpha$ in SN~2025bco. Our homogeneous
comparison makes the similarity quantitative: SN~2019vxm reaches
$M_r=-20.01$~mag and $\log_{10}(L_{gri}/{\rm erg\,s^{-1}})=43.09$, compared
with $-20.17$~mag and 43.16 for SN~2025bco, and the two sequences track one
another through approximately the first 100~d. Their opposing late-time
$g-r$ and $r-i$ trends also have the same sign, consistent with an increasing
H$\alpha$ contribution to $r$. The analogy is not exact: SN~2019vxm declines
more slowly after 100~d and maintains
$\log_{10}(L_{\rm H\alpha}/{\rm erg\,s^{-1}})\simeq41.8$ through about
$+350$~d, whereas SN~2025bco fades to approximately 40.8. Differences in
passband, cadence, and adopted phase zero also preclude sub-day alignment.

The comparison light curves in
Figs.~\ref{fig:sn2025bco_absolute_r_comparison} and
\ref{fig:sn2025bco_bolometric_comparison} further show that SN~2025bco is
luminous but not an analogue of the most persistent extreme events. Its
first $\sim100$~d overlap the luminous, slowly evolving Type~IIn population,
whereas after $\sim250$~d it fades more rapidly than SNe~2010jl and
2021acya, and also more rapidly than SN~2019vxm. Spectroscopically, it
likewise occupies an intermediate position:
the H$\alpha$ luminosity is above that of SNe~2005ip and 2006jd but below
that of SNe~2010jl, 2021acya, and 2021adxl, while SN~2019vxm evolves from
the same luminosity scale to a more persistent late-time interaction output
(Fig.~\ref{fig:sn2025bco_halpha_comparison}). This combination of high
luminosity, a broad maximum, and persistent H$\alpha$ supports an
interaction-powered interpretation of the optical evolution, but does not
by itself determine the duration of shock energy injection.

The CSM-only fit through $+200.7$~d does not imply that SN~2025bco
synthesised no $^{56}$Ni. The present data do not
isolate a radioactive component: there is no clean cobalt-decay tail, and
the measurements that resume after $+298$~d are sparse and increasingly
affected by H$\alpha$ in the $r$ and ATLAS $o$ passbands. We therefore do
not use those points to infer a radioactive fraction or a total interaction
energy. Such an energy budget would require a line-inclusive UV--optical--NIR
bolometric light curve rather than either the common-band $L_{gri}$ or the
continuum-only $L_{\rm BB}$ used here.

\subsection{Constraints on the hydrogen-rich circumstellar material}

Several complementary diagnostics support interaction with dense H-rich
CSM, although its full radial extent and structure remain uncertain.
First, the broad optical rise and the early
UV--optical blackbody evolution imply an increasing effective emitting area:
while the
temperature decreases from approximately $(2.3$--$2.6)\times10^4$~K to
$1.3\times10^4$~K during the first month, the inferred radius expands from
$4.8\times10^{14}$ to $1.8\times10^{15}$~cm. Second, the spectra remain
Balmer dominated, with a narrow H$\alpha$ core on extended wings and no
transition to an ordinary nebular spectrum over the useful sequence.
Third, the H$\alpha$ evolution changes character: its resolution-corrected
effective total-profile FWHM is only $1100$--$1600~{\rm km\,s^{-1}}$ at early phases, reaches a
minimum of roughly $700$--$1200~{\rm km\,s^{-1}}$ at $+34$ to $+70$~d, and
then grows to $3.7$--$4.6\times10^3~{\rm km\,s^{-1}}$ by $+133$ to
$+156$~d as the pEW increases. Similar changes from electron-scattering
wings formed in optically thick CSM to more direct emission from the
post-shock region are commonly observed in long-lived SNe~IIn
\citep[e.g.][]{Chugai2001MNRAS.326.1448C,Huang2018MNRAS.475.1261H,
Fransson2014ApJ...797..118F,Dessart2015MNRAS.449.4304D,
Moran2023A&A...669A..51M,Farias2024ApJ...977..152F}.
For SN~2025bco, however, the effective total-profile FWHM integrates the full blended
profile and is not treated as a direct CSM, shock, or ejecta velocity.

The full-spectrum comparisons show an early blue, Balmer-dominated
spectrum resembling SNe~2010jl and 2019vxm, followed by broader Balmer
profiles similar to SNe~2019vxm and 2021adxl at later epochs
(Fig.~\ref{fig:sn2025bco_full_spectral_comparison}). SN~2025bco does not
develop the rich metal-line spectrum of SN~2005ip, and its H$\alpha$
luminosity remains below those of SNe~2010jl and 2021acya over the
sampled intervals. These changes are consistent with an evolving optical
depth and line-forming region. The \textsc{CMFGEN} comparison provides
a qualitative illustration: model X broadly resembles the Balmer
morphology through $+85.6$~d, but predicts a narrower H$\alpha$
profile than observed from $+108.6$~d onwards
(Fig.~\ref{fig:sn2025bco_cmfgen_modelx}).

Within the adopted one-zone \textsc{MOSFiT} prescription, the light curve
strongly favours the low-$s$, nearly constant-density limit over a single
steady-wind density law:
the free fit gives $s=0.08^{+0.09}_{-0.05}$, the fixed-$s=0$ solution has
essentially the same evidence and residuals, and the fixed-$s=2$ solution is
disfavoured by $\Delta\ln Z=-30.8$. The characteristic mass and velocity
scales are also stable to removing the nominal $r$ band, at approximately
$M_{\rm ej}\simeq7$--$8~M_\odot$,
$M_{\rm CSM}\simeq2.4$--$2.6~M_\odot$, and
$v_{\rm ej}\simeq7.8\times10^3~{\rm km\,s^{-1}}$, with a derived
$E_{\rm k}\simeq(2.5$--$2.6)\times10^{51}$~erg. These values place the
interacting mass on the scale of a few solar masses found in recent Type~IIn
analyses \citep{Ransome2025ApJ...987...13R,Hiramatsu2024ApJ...964..181H,
Gagliano2025ApJ...989..182G}, below the $\gtrsim5~M_\odot$ inferred for
SN~2021adxl \citep{Brennan2024A&A...690A.259B} and far below the extreme
$\sim20~M_\odot$ CSM of SN~2015da
\citep{Smith2024MNRAS.530..405S}.

The input ejecta and CSM masses of model X are of the same order as the
\textsc{MOSFiT} estimates, but its kinetic energy is lower and its inner
CSM radius is larger (Section~\ref{sec:spec:modeling}). Its wind-like
density profile also differs from the low-$s$ solution. The spectral
resemblance is therefore not an independent measurement of the
light-curve parameters or a joint fit of the two data sets: optically
thick interaction can produce similar Balmer morphology in different
CSM configurations \citep{Dessart2023A&A...677A.105D}.

The compact initial CSM extent inferred from the light-curve model
must be distinguished from the evolving effective blackbody radius.
The latter reaches approximately 120~AU by $+30$~d, but is not a direct
measurement of either the initial CSM boundary or the shock position.
Distinguishing these radii does not establish their physical consistency:
we have not tested whether the compact initial CSM solution can reproduce
the observed radius evolution and late-time spectra in a self-consistent
dynamical calculation.

Extrapolating the fiducial diffusion prescription to $+342.9$~d gives a
total luminosity of approximately $10^{42}$~erg~s$^{-1}$, numerically above
the measured H$\alpha$ luminosity of approximately
$6.4\times10^{40}$~erg~s$^{-1}$. This is only a luminosity-scale comparison
beyond the fitted interval, not an integrated energy budget or an estimate
of the power available to produce H$\alpha$. The model does not calculate
hydrogen ionisation or line formation, and its diffusion prescription has
not been validated at these late phases. Thus, this extrapolation does not
establish diffusion as the power source of the late H$\alpha$ emission.
Interaction with more extended, lower-density CSM or continued heating
by a reverse shock could contribute to the late H$\alpha$ emission.
Previously shocked gas in a cool dense shell is one possible emitting
region. The data do not establish whether an additional CSM component
is present or constrain its mass.

These numerical scales remain conditional on spherical symmetry, a single
power-law CSM, a fixed opacity and conversion efficiency, and the adopted
thermal SED. The fitted $s$ lies close to a prior boundary, and the initial
inner radius $R_0$ spans approximately 2--21~AU across the fixed-$s$, free-$s$,
and no-$r$ variants. The model comparison favours a low-$s$ component over
a single $r^{-2}$ wind within this prescription; it neither measures a
homogeneous spherical shell nor excludes wind-like material at larger radii. This
distinction is important because spectropolarimetric samples show that
axisymmetric or otherwise non-spherical CSM is common among SNe~IIn and can
alter both the luminosity-conversion efficiency and the observed line
profiles \citep{Kumar2019MNRAS.488.3089K,Smith2020MNRAS.499.3544S,
Bilinski2024MNRAS.529.1104B}. SN~2025bco has no
spectropolarimetry; the present data therefore cannot distinguish among a
disk, a torus, a clumpy shell, or a radially layered quasi-spherical CSM
distribution.

\subsection{Implications for the pre-supernova mass loss}

The few-solar-mass scale inferred for the compact CSM component is
conditional on the one-zone light-curve model. Producing this dense
component requires enhanced pre-SN mass loss. Within the adopted model,
the low-$s$ preference suggests a departure from a simple steady-wind
density profile; episodic or eruptive mass loss is one possible origin
\citep{Smith2014ARA&A..52..487S,Moriya2014MNRAS.439.2917M,
Ofek2014ApJ...789..104O,Strotjohann2021ApJ...907...99S}.
Eruptive mass loss from an
LBV-like star can create dense shells, while binary mass transfer, a
common-envelope episode, or a merger can enhance the mass-loss rate and impose
an axisymmetric or layered geometry
\citep{Gal-Yam2007ApJ...656..372G,Smith2011MNRAS.415..773S,
Chevalier2012ApJ...752L...2C,Quataert2012MNRAS.423L..92Q,
Fuller2017MNRAS.470.1642F,Woosley2017ApJ...836..244W}.
Recent detailed Type~IIn studies have
invoked both channels and, in several cases, have concluded that the observed CSM
can be explained only after allowing binary interaction to shape or power an
LBV-like eruption \citep{Brennan2024A&A...690A.259B,
Hiramatsu2024ApJ...964..181H,Gagliano2025ApJ...989..182G,
BaerWay2025ApJ...983..101B}.

The present observations do not select uniquely between these possibilities.
In particular, the low-resolution spectra do not resolve a narrow,
unaccelerated CSM velocity that could convert radius into a reliable ejection
time or luminosity into a mass-loss rate. We also lack polarimetry, a
multiwavelength shock-energy inventory, a direct progenitor constraint, and
a measurement of the local stellar population. The one-dimensional value of
$s$, by itself, cannot supply these missing constraints. We therefore regard
an LBV-like eruptive episode and binary-mediated mass loss as plausible
channels, but do not identify either as the progenitor mechanism of
SN~2025bco.

A resolved narrow-line velocity, continued late-time optical/NIR
spectroscopy, X-ray and radio monitoring, and spectropolarimetry would
help constrain the CSM extent and geometry. Together with tailored
radiation-hydrodynamic and non-LTE calculations, these observations could
place tighter constraints on the pre-SN mass-loss history.

\section{Conclusions}
We have presented densely sampled multiband photometry and 33 optical spectra
of SN~2025bco, spanning $+3.8$ to $+426.5$~d after the adopted explosion
epoch. We combined its
light-curve, continuum, and emission-line
evolution with homogeneous comparisons to classical and recent SNe~IIn, a
CSM-interaction fit restricted to the densely sampled interval through
$+200.7$~d, and a qualitative comparison to a published
\textsc{CMFGEN} interaction sequence. Our main conclusions are as follows.

\begin{enumerate}
    \item We infer an explosion epoch of
    ${\rm MJD}=60713.3\pm0.3$. SN~2025bco reached
    $r$-band maximum at ${\rm MJD}=60757.8$, corresponding to an
    observer-frame rise time of $44.5\pm1.4$~d, an apparent magnitude of
    $m_{r,\rm max}=15.86\pm0.10$~mag, and
    $M_{r,\rm max}=-20.17\pm0.18$~mag. The broad maximum, high luminosity,
    and persistent narrow-centred Balmer emission establish SN~2025bco as a
    luminous, slowly evolving Type~IIn SN.

    \item The pseudo-bolometric light curve peaks at
    $\log_{10}(L_{gri}/{\rm erg\,s^{-1}})=43.16$. During the first month,
    UV--optical SED fits show the continuum temperature decreasing from
    approximately $(2.3$--$2.6)\times10^4$ to
    $1.3\times10^4$~K while the blackbody radius grows from
    $4.8\times10^{14}$ to $1.8\times10^{15}$~cm. The slow light-curve
    evolution is compatible with delayed release of interaction energy.

    \item The spectral sequence remains dominated by H$\alpha$ and H$\beta$,
    without a transition to an ordinary nebular Type~II spectrum over the
    useful observing interval. The resolution-corrected effective total-profile
    H$\alpha$ FWHM is
    approximately $1100$--$1600~{\rm km\,s^{-1}}$ through $+18.1$~d,
    reaches a broad minimum of roughly $700$--$1200~{\rm km\,s^{-1}}$
    between $+34$ and $+70$~d, and increases to
    $3.7$--$4.6\times10^3~{\rm km\,s^{-1}}$ between $+133$ and $+156$~d as the
    H$\alpha$ pEW grows. Strong H$\alpha$ is still detected at $+342.9$~d.
    The transition from a narrow core with extended scattering wings to a
    stronger intermediate-width base is consistent with changes in optical
    depth and the line-forming region; this blended width is not a direct CSM or shock
    velocity.

    \item SN~2019vxm shows similar light-curve and colour evolution:
    the two events have comparable $M_r$ and $L_{gri}$ peaks and track
    one another for approximately 100~d, although
    SN~2019vxm subsequently declines more slowly and maintains a higher
    late-time H$\alpha$ luminosity. The late Balmer-dominated spectrum of
    SN~2025bco resembles SNe~2019vxm and 2021adxl, without the rich
    narrow-line spectrum of SN~2005ip or the prominent Ca~II emission of
    SN~2006jd. Over the sampled intervals, its H$\alpha$ luminosity lies
    above SNe~2005ip and 2006jd but below SNe~2010jl, 2021acya, and
    2021adxl. These comparisons place SN~2025bco among long-lived
    interacting events with differing line and continuum evolution.

    \item A \textsc{MOSFiT} \texttt{csm} fit to the densely sampled
    $-19.9$ to $+200.7$~d interval gives characteristic scales of
    $M_{\rm ej}=7.2^{+0.6}_{-0.5}~M_\odot$,
    $M_{\rm CSM}=2.62^{+0.07}_{-0.11}~M_\odot$,
    $v_{\rm ej}=7790^{+100}_{-90}~{\rm km\,s^{-1}}$, and
    $E_{\rm k}=2.61^{+0.20}_{-0.15}\times10^{51}$~erg. Within this
    one-zone prescription, the low-$s$, nearly constant-density limit is
    strongly favoured over a single $r^{-2}$ steady wind. The mass and
    velocity scales are stable to the fixed-$s=0$ and no-$r$ tests, whereas
    the initial inner CSM radius $R_0$ varies from approximately 2 to 21~AU. These
    quantities are conditional model scales, not a unique CSM reconstruction
    or total interaction-energy budget; the sparse, line-dominated measurements
    after $+298$~d were not included in the likelihood. The fiducial solution
    corresponds to early shock input followed by diffusion.

    \item The reference \textsc{CMFGEN} model-X sequence broadly resembles
    the Balmer morphology between $+33.7$ and $+85.6$~d, but predicts a
    narrower H$\alpha$ profile than observed from $+108.6$~d onwards. Its input
    masses are of the same order as the light-curve estimates, but its
    energy and CSM density structure differ. The comparison is consistent
    with optically thick interaction, not an independent measurement of
    the parameters of SN~2025bco. Neither model selects a unique geometry
    or progenitor channel.
\end{enumerate}

The combined evidence supports an interaction-powered origin for the
optical evolution of SN~2025bco. The light-curve fit implies a compact CSM
component with a model-dependent mass scale of a few solar masses, but its
connection to the long-lived hydrogen emission remains uncertain.
An LBV-like eruptive episode and binary-mediated
mass loss can both produce such an environment, but the present data do not
distinguish between them. A resolved narrow-line velocity, late-time optical
and near-infrared spectroscopy, X-ray and radio monitoring, and
spectropolarimetry would constrain the CSM extent and geometry and motivate a
tailored multidimensional radiation-hydrodynamic and non-LTE calculation of
the pre-supernova mass-loss history.

\section*{Data availability}
The photometric data for SN~2025bco presented in this study will be
available at the CDS via the catalogue associated with this article.
The spectra presented in this study will be made available through the
Weizmann Interactive Supernova Data Repository
(WISeREP; \citealt{Yaron2012PASP..124..668Y}).

\begin{acknowledgements} This work is funded by the Strategic Priority Research Program of the Chinese Academy of Sciences grants No.~XDB0550102 (part of No.~XDB0550100) and No.~XDB0550303 (part of No.~XDB0550300), the National Natural Science Foundation of China grant No.~12303051, and the China Manned Space Program No.~CMS-CSST-2025-A14.

WXL is supported by the NSFC (Grant Nos. 12120101003 and 12373010), the National Key R\&D Program of China (Grant Nos. 2022YFA1602902 and 2023YFA1607804), the Strategic Priority Research Program of the Chinese Academy of Sciences (Grant Nos. XDB0550100 and XDB0550000), and the NAOC Programs (Grant Nos. E5ZB7801).
\par
This project has received funding from the European Research Council (ERC) under the European Union's Horizon Europe research and innovation programme (grant agreement No. 101221278, project OUTLIERS).

D.A. also acknowledges financial support from the Spanish Ministry of Science and Innovation (MICINN) under the 2021 Ram\'on y Cajal program MICINN RYC2021-032609.

FP acknowledges support from the MICINN under grant numbers PID2022-141915NB-C21 and PID2022-137779OB-C44.

This work is part of grant CEX2025-001609-S, awarded to the Instituto de Astrof\'isica de Canarias under the Severo Ochoa Centre of Excellence program and funded by MICIU/AEI/10.13039/501100011033.
ZG is supported by FONDECYT Iniciación project 11260176. This work is supported by the China-Chile Joint Research Fund (CCJRF No.2301) and the Chinese Academy of Sciences South America Center for Astronomy (CASSACA) Key Research Project E52H540301.

Based on observations made with the Nordic Optical Telescope, owned in
collaboration by the University of Turku and Aarhus University, and operated
jointly by Aarhus University, the University of Turku and the University of
Oslo, representing Denmark, Finland and Norway, the University of Iceland
and Stockholm University at the Observatorio del Roque de los Muchachos, La
Palma, Spain, of the Instituto de Astrofisica de Canarias. The NOT data were
obtained under programme IDs 68-501, 70-018, 70-501, and 71-011. The data
presented here were obtained in part with ALFOSC, which is provided by the
Instituto de Astrofisica de Andalucia (IAA) under a joint agreement with the
University of Copenhagen and NOT.

The Liverpool Telescope is operated on the island of La Palma by Liverpool
John Moores University in the Spanish Observatorio del Roque de los Muchachos
of the Instituto de Astrofisica de Canarias with financial support from the
UK Science and Technology Facilities Council. This work makes use of
observations from the Las Cumbres Observatory global telescope network,
including FLOYDS spectroscopy obtained under programme KEY2023B-002. We
acknowledge the support of the staff of the Xinglong 2.16-m telescope. This
work was partially supported by the Open Project Program of the Key
Laboratory of Optical Astronomy, National Astronomical Observatories, Chinese
Academy of Sciences. Some of the observations reported in this paper were
obtained with the Southern African Large Telescope (SALT) under programme
2024-2-LSP-001 (PI: D. A. H. Buckley).

This work uses data from the University of Hawaii's ATLAS project, funded
through NASA grants NN12AR55G, 80NSSC18K0284, and 80NSSC18K1575, with
contributions from Queen's University Belfast, STScI, SAAO, and the
Millennium Institute of Astrophysics, Chile. The ZTF forced-photometry
service was funded under the Heising--Simons Foundation grant 12540303 (PI:
Graham). This work makes use of ASAS-SN data products. ASAS-SN is funded by
the Gordon and Betty Moore Foundation through grants GBMF5490 and GBMF10501
and by the Alfred P. Sloan Foundation through grant G-2021-14192. We
acknowledge the use of public data from the \textit{Swift} data archive.

This work has made use of data from the European Space Agency (ESA) mission
\textit{Gaia}, processed by the \textit{Gaia} Data Processing and Analysis
Consortium (DPAC). Funding for DPAC has been provided by national
institutions, in particular the institutions participating in the
\textit{Gaia} Multilateral Agreement.

Funding for the Sloan Digital Sky Survey IV has been provided by the Alfred
P. Sloan Foundation, the U.S. Department of Energy Office of Science, and
the Participating Institutions. SDSS-IV acknowledges support and resources
from the Center for High-Performance Computing at the University of Utah.
SDSS-IV is managed by the Astrophysical Research Consortium for the
Participating Institutions of the SDSS Collaboration, including the
Brazilian Participation Group, the Carnegie Institution for Science,
Carnegie Mellon University, the Center for Astrophysics $|$ Harvard \&
Smithsonian, the Chilean Participation Group, the French Participation
Group, Instituto de Astrofisica de Canarias, The Johns Hopkins University,
the Kavli Institute for the Physics and Mathematics of the Universe (IPMU) /
University of Tokyo, the Korean Participation Group, Lawrence Berkeley
National Laboratory, Leibniz Institut f\"ur Astrophysik Potsdam (AIP),
Max-Planck-Institut f\"ur Astronomie (MPIA Heidelberg), Max-Planck-Institut
f\"ur Astrophysik (MPA Garching), Max-Planck-Institut f\"ur
Extraterrestrische Physik (MPE), National Astronomical Observatories of
China, New Mexico State University, New York University, University of Notre
Dame, Observat\'orio Nacional / MCTI, The Ohio State University,
Pennsylvania State University, Shanghai Astronomical Observatory, the United
Kingdom Participation Group, Universidad Nacional Aut\'onoma de M\'exico,
University of Arizona, University of Colorado Boulder, University of Oxford,
University of Portsmouth, University of Utah, University of Virginia,
University of Washington, University of Wisconsin, Vanderbilt University,
and Yale University.

\newline{}The authors used OpenAI\textquoteright{}s ChatGPT to assist with language editing. The authors reviewed and verified the AI-assisted content and take full responsibility for the final manuscript.
\end{acknowledgements}

\begin{appendix}
\onecolumn
\section{Observations and data reduction}
\label{app:observations_data_reduction}

\subsection{Follow-up photometry}

We obtained Sloan $ugriz$ follow-up imaging of SN~2025bco with the Thai Robotic Telescope (TRT),
the Liverpool Telescope (LT) equipped with IO:O
\citep{Steele2004AN....325..519S}, and the 1-m telescopes of
the Las Cumbres Observatory (LCO) network equipped with Sinistro cameras
\citep{Brown2013PASP..125.1031B}.
We started from the facility-reduced images, including the BANZAI products
for LCO.  Exposures obtained with the same instrumental setup during a
visit were astrometrically aligned and combined when this improved the
signal-to-noise ratio; individual LCO exposures were retained as separate
epochs.

The follow-up images were analysed with the Automated Photometry of
Transients pipeline (\textsc{AutoPhOT};
\citealt{Brennan2022A&A...667A..62B}).  Host-galaxy light was removed by
subtracting archival pre-explosion SDSS $ugriz$ templates with
\textsc{HOTPANTS} \citep{Becker2015ascl.soft04004B}.
We performed point-spread-function (PSF) photometry on the difference images.
We determined the photometric zero points from field stars using Gaia DR3 XP synthetic SDSS
photometry \citep{GaiaCollaboration2016A&A...595A...1G,
GaiaCollaboration2023A&A...674A..33G}.  Non-detections
were assigned $3\sigma$ limits from artificial-source tests.  Difference
images with a significant negative residual at the transient position,
poor morphology, strong fringing, or inconsistent measurements were
excluded after quantitative and visual inspection.  The reported uncertainties
include statistical, zero-point, and systematic contributions.

\subsection{Public survey and \textit{Swift} photometry}

We supplemented the follow-up observations with public photometry from
ATLAS, ZTF, ASAS-SN, and the UltraViolet/Optical Telescope (UVOT) on board
the Neil Gehrels \textit{Swift} Observatory.  The ATLAS forced-photometry
$c$- and $o$-band fluxes \citep{Tonry2018PASP..130f4505T,
Smith2020PASP..132h5002S} were processed separately in each band and combined
into one-day bins.  Of the 194 daily measurements, 187 passed the uncertainty
and light-curve-consistency checks; the seven excluded measurements are
not used in any fit.  Bins with signal-to-noise ratio greater than three
were converted to AB magnitudes, while the remainder were retained as
$3\sigma$ upper limits.

For ZTF, we used the public difference-photometry measurements
\citep{Bellm2019PASP..131a8002B,Graham2019PASP..131g8001G,
Masci2019PASP..131a8003M}.  Measurements were treated separately by
filter, exact duplicates were removed, and observations obtained within
the same UTC date were combined in flux space.  Positive-flux detections
and $5\sigma$ limiting magnitudes were retained.  ASAS-SN $g$-band fluxes
were likewise combined by observing date
\citep{Shappee2014ApJ...788...48S,Kochanek2017PASP..129j4502K,
Hart2023arXiv230403791H}; measurements between $4\sigma$
and $5\sigma$ are shown only as candidates and are not used to set the
explosion epoch or light-curve-model parameters.

The \textit{Swift}/UVOT images were co-added by epoch and measured after
subtracting the host-galaxy count rates from template images, following
the standard UVOT aperture-photometry prescriptions
\citep{Roming2005SSRv..120...95R,Poole2008MNRAS.383..627P,
Breeveld2011AIPC.1358..373B,Brown2009AJ....137.4517B}.
Coincidence-loss, aperture, and
long-term-sensitivity corrections were applied.  The UVW2, UVM2, UVW1,
$U$, $B$, and $V$ measurements are retained in the native UVOT Vega system;
the UVOT optical bands were not transformed to the ground-based Johnson
system.  Ground-based measurements are reported in the AB system.  No
averaging was performed between different surveys, and no $S$- or
$K$-corrections were applied.

\subsection{Spectroscopy}

The spectroscopic sequence combines LT/SPRAT, NOT/ALFOSC, XL216/BFOSC,
LCO/FLOYDS, and SALT/RSS observations
(Table~\ref{tab:sn2025bco_spectroscopic_log}).
The LT and its SPRAT spectrograph are described by \citet{Steele2004AN....325..519S}
and \citet{Piascik2014SPIE.9147E..8HP}, respectively.  For
LT/SPRAT we retained the pipeline basic CCD corrections and smooth
instrumental response, but rederived a two-dimensional wavelength solution
from each epoch's Xe arc, with rms residuals of 0.69--1.42~\AA. Cosmic-ray
masking and flux-conserving rectification preceded local sky subtraction
and profile-weighted extraction. Repeat exposures were continuum-scaled
and inverse-variance combined, propagating their scatter. The final
2$\times$2-binned epoch was treated separately; one very low-S/N exposure
was rejected (Table~\ref{tab:sn2025bco_spectroscopic_log}).

The NOT/ALFOSC spectra were reduced with \textsc{PypeIt} v1.18.1
\citep{prochaska2020}.  The reduction included bias and flat-field
corrections, cosmic-ray rejection, optimal one-dimensional extraction,
arc-lamp wavelength calibration, and sensitivity calibration using
spectrophotometric standards.  For the 2025 June 19 spectrum, an empirical
trace derived from spatial centroids in the two-dimensional science frame
and the same-night BD+33~2642 standard were adopted after the default
extraction and a high-airmass standard were found to bias the blue
continuum.  The XL216/BFOSC spectra were reduced with standard long-slit CCD
procedures and flux calibrated with spectrophotometric standards using
IRAF response functions \citep{Tody1986SPIE..627..733T,
Tody1993ASPC...52..173T}.  For SALT/RSS
\citep{Buckley2006SPIE.6267E..0ZB,Burgh2003SPIE.4841.1463B}
we adopted the facility-reduced,
wavelength- and flux-calibrated one-dimensional spectrum.

Three FLOYDS spectra were obtained with the LCO 2-m telescope at Haleakala
using a $2.0''$ slit \citep{Brown2013PASP..125.1031B}. We adopted the
BANZAI-FLOYDS pipeline products, retaining their extraction, instrumental
response, and telluric correction. The associated two-dimensional products
and extracted sky spectra were used to check the wavelength solution and
instrumental width. The local [O~I] $\lambda6300$ sky-line widths, transported
to H$\alpha$ with the wavelength-solution dispersion, give observed-frame
FWHM values of 14.7, 18.1, and 15.2~\AA. We propagate an uncertainty of at
least 10\%, increased where the sky and arc estimates differ. Residual
red-end fringing is retained in the archived spectra; photometric anchors
are restricted to 4000--7800~\AA, and the temperature and H$\alpha$ analyses
use the same rest-frame windows as for the other instruments.

All spectra were placed on air-heliocentric wavelengths before photometric
anchoring; the NOT vacuum-to-air conversion retained, rather than repeated,
its existing heliocentric correction. Local sky lines at 5577, 6300, and
6364~\AA\ verified the zero points, with small offsets removed only when
multiple reliable lines agreed. For LT, their median absolute residual is
0.61~\AA; a minimum 1~\AA\ zero-point uncertainty is propagated.
SN lines were not calibration anchors. SALT lacks an equivalent extracted-sky
check and remains display-only. No uniform telluric correction was imposed.

Finally, a scalar photometric correction was obtained by comparing band
flux densities within about three days with median spectral fluxes near
the corresponding effective wavelengths. This approximate calibration is
not passband-integrated synthetic photometry; inter-band scatter enters
the scale uncertainty, and no colour tilt is applied. The anchored spectra
were then corrected for Milky Way extinction,
$E(B-V)_{\rm MW}=0.019$~mag with $R_V=3.1$, and transformed to the rest
frame at $z_{\rm hel}=0.036330$, without nominal host-extinction correction.
Phases remain in the observer frame relative to
$t_{\rm exp}={\rm MJD}\ 60713.3$.

\section{Photometric measurements}
\label{app:photometric_measurements}

\noindent\begin{minipage}[t]{0.43\linewidth}
Table~\ref{tab:sn2025bco_photometric_measurements} samples the photometry in Fig.~\ref{fig:sn2025bco_multiband_lightcurve}.
The full machine-readable table contains 666 measurements: 655 detections, ten upper limits, and one $4$--$5\sigma$ ASAS-SN candidate.
Apparent magnitudes have no plotting offsets or extinction corrections. Phases are observer-frame days since the adopted explosion epoch.
\end{minipage}\hfill
\refstepcounter{table}\label{tab:sn2025bco_photometric_measurements}%
\begin{minipage}[t]{0.54\linewidth}
\centering
\scriptsize
Table~\thetable: Excerpt from the SN~2025bco multiband photometry.
\par\smallskip
\setlength{\tabcolsep}{2.2pt}
\begin{tabular}{@{}rrlrrll@{}}
\hline\hline
MJD & Phase & Filter & Magnitude & Error & System & Source \\
\hline
60693.456863 & $-19.9$ & $g$    & $>19.624$ & $\cdots$ & AB   & ZTF \\
60700.560000 & $-12.8$ & $c$    & $>20.831$ & $\cdots$ & AB   & ATLAS \\
60714.431699 & $+1.1$  & $g$    & 18.420 & 0.206 & AB   & ASAS-SN$^{a}$ \\
60716.639177 & $+3.3$  & $u$    & 17.438 & 0.127 & AB   & LCO \\
60717.197286 & $+3.9$  & $g$    & 17.535 & 0.034 & AB   & LT \\
60717.561000 & $+4.2$  & UVW2   & 15.430 & 0.075 & Vega & Swift/UVOT \\
60746.124915 & $+32.8$ & $g$    & 15.975 & 0.011 & AB   & TRT \\
\hline
\end{tabular}
\par\smallskip
\raggedright
\textit{Notes.} The complete table will be available in machine-readable form at
the CDS. Upper limits are denoted by $>$ and have no magnitude uncertainty.
$^{a}$ A $4$--$5\sigma$ candidate retained for display but excluded from the
timing and light-curve-model fits.
\end{minipage}

\section{Spectroscopic observation log}
\label{app:spectroscopic_log}

Table~\ref{tab:sn2025bco_spectroscopic_log} lists all 33 optical spectra.

\begingroup
\footnotesize
\setlength{\tabcolsep}{3pt}
\begin{longtable}{@{}lrrllccc@{}}
\caption{Log of spectroscopic observations of SN~2025bco.}
\label{tab:sn2025bco_spectroscopic_log}\\
\hline\hline
Date (UT) & MJD & Phase$^{a}$ & Tel./instrument & Setup &
Exp. (s) & Range$^{b}$ (\AA) & FWHM$^{c}$ (\AA) \\
\hline
\endfirsthead
\caption{continued.}\\
\hline\hline
Date (UT) & MJD & Phase$^{a}$ & Tel./instrument & Setup &
Exp. (s) & Range$^{b}$ (\AA) & FWHM$^{c}$ (\AA) \\
\hline
\endhead
\hline
\endfoot
\hline
\multicolumn{8}{p{0.96\textwidth}}{\footnotesize
\textit{Notes.} $^{a}$ Observer-frame days relative to the adopted explosion
epoch, $t_{\rm exp}={\rm MJD}\ 60713.3$; the listed MJD is the start of
the first science exposure used in the final spectrum.
$^{b}$ Useful air-heliocentric wavelength range of the final flux-calibrated
spectrum. For LCO/FLOYDS the listed range is used for display; residual
red-end fringing limits weak-line interpretation, and the full native
coverage is retained in the archive.
$^{c}$ Instrumental FWHM for the corresponding setup, as adopted in the
line-profile analysis. For LT/SPRAT this is the effective sky-line width
after rectification and coaddition, transported to H$\alpha$ as described
in the text. LCO/FLOYDS uses the local sky-line width transported to
H$\alpha$. The SALT/RSS value is the median FWHM measured from
the associated Ar arc spectrum.
$^{d}$ Two of the three 900-s LT exposures were retained; the third was
rejected because of its very low signal-to-noise ratio and anomalously large
fraction of negative samples.}\\
\endlastfoot
2025-02-11 & 60717.10963 & $+3.8$   & LT/SPRAT     & SPRAT            & 1200              & 4204--7893 & 19.7 \\
2025-02-13 & 60719.09988 & $+5.8$   & LT/SPRAT     & SPRAT            & $3\times600$       & 4204--7893 & 19.5 \\
2025-02-14 & 60720.20544 & $+6.9$   & LT/SPRAT     & SPRAT            & $3\times600$       & 4204--7893 & 19.9 \\
2025-02-16 & 60722.09238 & $+8.8$   & NOT/ALFOSC   & G4, $1.3''$      & $2\times900$       & 3502--8997 & 21.1 \\
2025-02-16 & 60722.11615 & $+8.8$   & LT/SPRAT     & SPRAT            & $3\times600$       & 4204--7893 & 19.9 \\
2025-02-19 & 60725.17653 & $+11.8$  & LT/SPRAT     & SPRAT            & $3\times600$       & 4204--7893 & 19.8 \\
2025-02-19 & 60725.44314 & $+12.1$  & LCO/FLOYDS   & $2.0''$          & 2700              & 3500--9000 & 14.7 \\
2025-02-20 & 60726.19247 & $+12.9$  & NOT/ALFOSC   & G4, $1.0''$      & 900               & 3502--8994 & 16.2 \\
2025-02-20 & 60726.60291 & $+13.3$  & LCO/FLOYDS   & $2.0''$          & 2700              & 3500--9000 & 18.1 \\
2025-02-21 & 60727.12075 & $+13.8$  & LT/SPRAT     & SPRAT            & $3\times600$       & 4204--7893 & 19.0 \\
2025-02-22 & 60728.12410 & $+14.8$  & LT/SPRAT     & SPRAT            & $3\times600$       & 4204--7893 & 20.3 \\
2025-02-24 & 60730.09649 & $+16.8$  & LT/SPRAT     & SPRAT            & $3\times600$       & 4204--7893 & 20.2 \\
2025-02-25 & 60731.08168 & $+17.7$  & LT/SPRAT     & SPRAT            & $3\times600$       & 4204--7893 & 19.2 \\
2025-02-25 & 60731.45878 & $+18.1$  & LCO/FLOYDS   & $2.0''$          & 2700              & 3500--9000 & 15.2 \\
2025-03-13 & 60747.08510 & $+33.7$  & NOT/ALFOSC   & G4, $1.3''$      & 600               & 3501--8997 & 21.1 \\
2025-03-21 & 60755.01235 & $+41.7$  & LT/SPRAT     & SPRAT            & 900               & 4204--7893 & 19.6 \\
2025-03-23 & 60757.07900 & $+43.7$  & LT/SPRAT     & SPRAT            & 900               & 4204--7893 & 19.8 \\
2025-03-23 & 60757.09515 & $+43.8$  & NOT/ALFOSC   & G4, $1.0''$      & 600               & 3499--8995 & 16.2 \\
2025-03-29 & 60763.69148 & $+50.3$  & XL216/BFOSC  & NewG4, $2.3''$   & 3000              & 3850--8000 & 26.5 \\
2025-04-05 & 60770.67503 & $+57.3$  & XL216/BFOSC  & NewG4, $2.3''$   & 1800              & 3850--8000 & 26.5 \\
2025-04-09 & 60774.68838 & $+61.3$  & XL216/BFOSC  & NewG4, $1.8''$   & 1800              & 3850--8000 & 20.9 \\
2025-04-14 & 60779.61301 & $+66.3$  & XL216/BFOSC  & NewG4, $1.8''$   & 1800              & 3850--8000 & 20.9 \\
2025-04-16 & 60781.03293 & $+67.7$  & LT/SPRAT     & SPRAT            & 900               & 4204--7893 & 19.1 \\
2025-04-18 & 60783.03955 & $+69.7$  & NOT/ALFOSC   & G4, $1.0''$      & 600               & 3501--8994 & 16.2 \\
2025-04-24 & 60789.05485 & $+75.7$  & LT/SPRAT     & SPRAT            & 900               & 4204--7893 & 20.1 \\
2025-05-03 & 60798.96812 & $+85.6$  & LT/SPRAT     & SPRAT            & 900               & 4204--7893 & 19.3 \\
2025-05-15 & 60810.96786 & $+97.6$  & LT/SPRAT     & SPRAT            & 900               & 4204--7893 & 18.9 \\
2025-05-26 & 60821.94167 & $+108.6$ & LT/SPRAT     & SPRAT            & 900               & 4204--7893 & 20.3 \\
2025-06-09 & 60835.92896 & $+122.6$ & LT/SPRAT     & SPRAT            & 900               & 4204--7893 & 19.2 \\
2025-06-19 & 60845.99381 & $+132.7$ & NOT/ALFOSC   & G4, $1.0''$      & 600               & 3501--8997 & 16.2 \\
2025-07-12 & 60868.90507 & $+155.6$ & NOT/ALFOSC   & G4, $1.0''$      & 900               & 3501--8996 & 16.2 \\
2026-01-16 & 61056.24456 & $+342.9$ & LT/SPRAT     & SPRAT            & $2\times900^{d}$   & 4204--7893 & 22.1 \\
2026-04-09 & 61139.86499 & $+426.5$ & SALT/RSS     & PG0700, $1.5''$  & 2400              & 3584--7458 & 8.6 \\
\end{longtable}
\endgroup

\clearpage
\section{MOSFiT posterior distributions}
\label{app:mosfit_posteriors}

\begin{figure}[!ht]
    \centering
    \includegraphics[width=0.98\textwidth]{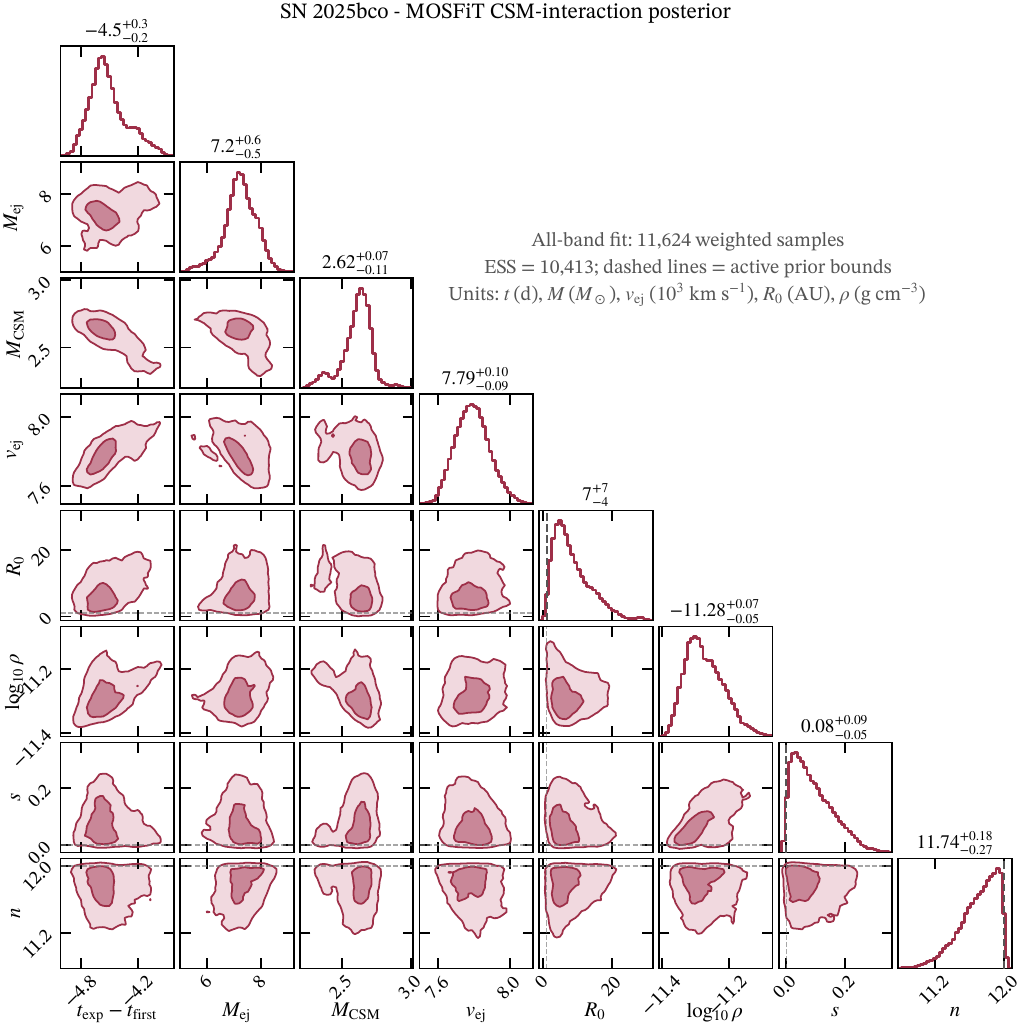}
    \caption{Weighted posterior distributions for the eight principal
    parameters of the fiducial all-band \textsc{MOSFiT} fit. Diagonal panels
    show the marginalised distributions and their weighted medians and
    16th--84th-percentile intervals. The two-dimensional contours enclose
    39.3\% and 86.5\% of the posterior probability. Grey dashed lines mark
    active prior boundaries. The velocity is in units of
    $10^3~{\rm km\,s^{-1}}$, $R_0$ is in AU, and $\rho_0$ is in
    ${\rm g\,cm^{-3}}$.}
    \label{fig:sn2025bco_mosfit_corner}
\end{figure}

Figure~\ref{fig:sn2025bco_mosfit_corner} shows the posterior distributions
of the eight principal parameters of the fiducial all-band fit.

\FloatBarrier

\FloatBarrier 
\clearpage

\end{appendix}
\end{document}